\newif\ifreview
\reviewfalse  
\ifreview\PassOptionsToClass{linenumbers}{revtex4-2}\fi
\ifdefined\label
  \ifdefined\IfFormatAtLeastTF
    \let\KernelLabel\label
  \fi
\fi
\documentclass[11pt,onecolumn,prx,aps,groupedaddress,longbibliography,nofootinbib]{revtex4-2}

\ifdefined\KernelLabel
  \IfFormatAtLeastTF{2023-06-01}{\let\label\KernelLabel}{}
\fi
\usepackage{graphicx}
\usepackage{amsfonts,amscd,amsmath,amssymb,amsthm}
\usepackage{enumerate}
\usepackage{xcolor}
\usepackage[colorlinks = true]{hyperref}
\usepackage{physics}
\usepackage{booktabs,tabularx}
\usepackage{placeins}
\usepackage{tikz}
\usepackage{pgfplots}
\usepgfplotslibrary{groupplots}
\pgfplotsset{compat=1.18}
\usetikzlibrary{arrows.meta,positioning,fit,calc,shapes.geometric,shapes,backgrounds}
\newcolumntype{Y}{>{\raggedright\arraybackslash}X}

\graphicspath{{./figures/}}

\theoremstyle{definition}
\newtheorem{theorem}{Theorem}

\newtheorem{definition}{Definition}
\newtheorem{proposition}{Proposition}

\usepackage{etoolbox}
\makeatletter
\patchcmd{\@bibdataout@aps}{author="08",editor="1",pages="0",title="0"}%
                           {author="48",editor="1",pages="1",title="0"}{}{}
\ifdefined\IfFormatAtLeastTF
  \IfFormatAtLeastTF{2024-11-01}{\let\switch@array\relax}{}
\fi
\makeatother

\hypersetup{unicode=true,pdfauthor={Yule Su, Zhaokai Pan, Xiongfeng Ma},pdftitle={General Tagging Framework for Quantum Key Distribution},linkcolor=blue!50!black,citecolor=green!35!black,urlcolor=blue!50!black}
\pgfkeys{/tikz/align/center/.code={\pgfkeysalso{/tikz/align=flush center}}}

\begin{document}
\title{General Tagging Framework for Quantum Key Distribution}
\author{Yule Su}
\author{Zhaokai Pan}
\author{Xiongfeng Ma}
\email[Corresponding author: ]{xma@tsinghua.edu.cn}
\affiliation{Center for Quantum Information, Institute for Interdisciplinary Information Sciences, Tsinghua University, Beijing 100084, China}

\begin{abstract}
Security proofs of quantum key distribution (QKD) often assume ideal qubit sources and measurements. In practice, additional degrees of freedom can leak information to an eavesdropper. Alice and Bob can also use this information to distill more secret key by tagging their raw key bits. We generalize the tagging method of Gottesman, Lo, L\"utkenhaus, and Preskill to five cases distinguished by who knows the tag positions. Our framework is independent of the choice of QKD security proof. For each case, we give a key distillation procedure and derive its achievable rate. Applications include weak coherent pulses, double clicks in BB84, correlated phase noise, and photon loss in device-independent QKD. For two entangled pairs subject to a common phase flip with probability $10\%$, exploiting the correlation raises the rate from $0.5310$ to $0.7655$ secret bits per raw bit.
\end{abstract}
\maketitle

\begingroup
\makeatletter
\def\l@f@section{\addpenalty{\@secpenalty}\addvspace{.18em}}
\makeatother
\footnotesize\linespread{.90}\selectfont
\tableofcontents
\endgroup
\clearpage

\section{Introduction}\label{sec:I}

Quantum key distribution (QKD) allows two distant parties, Alice and Bob, to establish a secret key over a quantum channel and an authenticated public classical channel~\cite{bennett2014quantum,ekert1991quantum}. QKD has progressed from laboratory demonstrations to metropolitan networks~\cite{dynes2019cambridge}, integrated space-to-ground networks~\cite{chen2021integrated}, and real-time key distribution via microsatellite~\cite{li2025microsatellite}. As QKD moves into practical use, a central question is how much secret key Alice and Bob can distill from the data their devices actually produce.

Security proofs approach this question through entanglement distillation~\cite{lo1999unconditional,shor2000simple}, complementarity~\cite{koashi2009simple}, or bounds on the information available to an eavesdropper, Eve~\cite{devetak2005distillation,renner2008security}. Once Alice and Bob have sifted their data and estimated the relevant parameters, they distill the key in two steps. In information reconciliation (IR), they exchange public messages to correct discrepancies between their raw keys. In privacy amplification (PA), they compress the reconciled string to obtain a key nearly uniform and independent of Eve. In the quantum error correction picture, bit errors determine the cost of IR, while virtual phase errors determine how much compression PA requires.

The link between these errors and the observed data depends on the device model. For example, a security proof of the Bennett--Brassard 1984 (BB84) protocol may use a qubit model for both state preparation and measurement. An optical implementation involves additional degrees of freedom, including photon number, arrival time, and spectral modes~\cite{xu2020secure}. Some of this information can become available to Eve. Other information is recorded locally and can help Alice and Bob distill more key. We call a classical label that associates such side information with a raw key position a \emph{tag}.

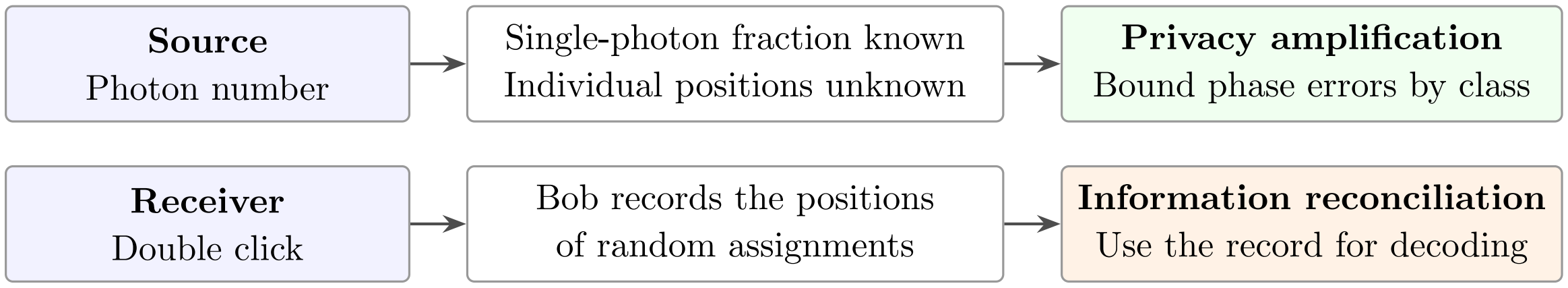
\begin{figure}[htbp]
\centering
\begin{tikzpicture}[
    cell/.style={rounded corners=2pt,draw=black!40,line width=.6pt,minimum height=1.13cm,align=center,font=\small,inner sep=3pt},
    flow/.style={->,>=Stealth,line width=.8pt,draw=black!70}]
  \node[cell,text width=3.75cm,fill=blue!5] (photon) at (0,0) {\textbf{Source}\\Photon number};
  \node[cell,text width=5.05cm] (unknown) at (5.18,0) {Single-photon fraction known\\Individual positions unknown};
  \node[cell,text width=4.7cm,fill=green!6!white] (pa) at (10.84,0) {\textbf{Privacy amplification}\\Bound phase errors by class};
  \node[cell,text width=3.75cm,fill=blue!5] (click) at (0,-1.57) {\textbf{Receiver}\\Double click};
  \node[cell,text width=5.05cm] (known) at (5.18,-1.57) {Bob records the positions\\of random assignments};
  \node[cell,text width=4.7cm,fill=orange!10] (ir) at (10.84,-1.57) {\textbf{Information reconciliation}\\Use the record for decoding};
  \foreach \a/\b in {photon/unknown,unknown/pa,click/known,known/ir}
    \draw[flow] (\a.east) -- (\b.west);
\end{tikzpicture}
\caption{Two uses of tags in key distillation. In the upper panel, Alice and Bob use bounds on the single-photon fraction and its phase-error rate to set the privacy amplification cost without identifying individual single-photon events. In the lower panel, Bob knows where he assigned random bits to double clicks. He can treat these positions as erasures when decoding Alice's key without revealing their locations.}
\label{fig:1}
\end{figure}

The tagging method of Gottesman, Lo, L\"utkenhaus, and Preskill (GLLP) illustrates one role of tags~\cite{gottesman2004security}. With weak coherent pulses, Alice and Bob can bound the fraction of single-photon detections without identifying their positions. This information constrains Eve's knowledge of the raw key. A detector record plays a different role. When Bob assigns a random bit to a double click, he still knows which bits he assigned at random and can use this information in decoding~\cite{ma2012improved}. Figure~\ref{fig:1} illustrates these two uses of a tag.

In general, Alice and Bob may know different parts of the tag record, and errors in different classes may be correlated. Which tags can the parties use in reconciliation? How much privacy can they certify across classes without announcing the tag positions?

We develop a general tagging framework for key distillation. We distinguish five cases according to who knows the tag positions and give a distillation procedure and an achievable rate for each. The security proof supplies a privacy bound for the string that enters reconciliation. This separation makes the framework independent of the method used to prove that bound. We use phase-error correction as a running example and show how entropy bounds enter directly. Table~\ref{tab:1} summarizes our main result.

\begin{table}[!htbp]
\caption{Key distillation for five cases of tag visibility. Each strategy uses a single global privacy amplification step. The rates are per accepted position before any class is removed. For a fixed reconciliation direction, $q^j$, $e_b^j$, and $\vartheta^j$ denote the fraction, bit-error rate, and privacy contribution per bit before IR of class $j$. We denote binary entropy by $h$ and write $\Theta=\sum_j q^j\vartheta^j$, $E_b=\sum_j q^j e_b^j$, and $[x]_+=\max\{x,0\}$. In Case~\ref{case:5}, $t$ labels the decoder's local classes and the parties can choose the better direction.}
\label{tab:1}
\centering
\small
\setlength{\tabcolsep}{4pt}
\renewcommand{\arraystretch}{1.13}
\begin{tabularx}{\linewidth}{@{}>{\raggedright\arraybackslash}p{.217\linewidth} Y >{\raggedright\arraybackslash}p{.315\linewidth} c@{}}
\toprule
Tag positions & Key distillation procedure & Achievable rate & Eq. \\
\midrule
\ref{case:1}. Public & Sift by class and reconcile the retained classes separately. & $\displaystyle\sum_j q^j[\vartheta^j-h(e_b^j)]_+$ & \eqref{eq:17} \\
\addlinespace[4pt]
\ref{case:2}. Shared privately by Alice and Bob & Fill selected classes with random bits and reconcile the full string. & $\displaystyle\sum_j q^j[\vartheta^j-h(e_b^j)]_+$ & \eqref{eq:23} \\
\addlinespace[4pt]
\ref{case:3}. Known only to the decoder & Keep all positions. Use the full record to decode one syndrome. & $\displaystyle\bigl[\Theta-\sum_j q^j h(e_b^j)\bigr]_+$ & \eqref{eq:25} \\
\addlinespace[4pt]
\ref{case:4}. Unknown to both parties & Reconcile at the overall error rate. Bound privacy by class. & $\displaystyle[\Theta-h(E_b)]_+$ & \eqref{eq:26} \\
\addlinespace[4pt]
\ref{case:5}. Different local records & Keep all positions. Decode with the local record in the chosen direction. & $\displaystyle\bigl[\Theta-\sum_t q^t h(e_b^t)\bigr]_+$ & \eqref{eq:29} \\
\bottomrule
\end{tabularx}
\end{table}

We apply the framework to four examples. We recover the GLLP rate for weak coherent pulses~\cite{gottesman2004security} and the improvement from using double-click records in BB84~\cite{ma2012improved}. For two successive entangled pairs with no bit errors, the gain per raw bit from keeping the test outcomes paired is half the mutual information between their phase errors. When the two pairs undergo the same random phase flip, exploiting their correlation halves the PA cost compared with treating them separately. In photonic device-independent QKD (DIQKD), the decoder can use its loss record to reduce the cost of IR~\cite{ma2012improved}. We quantify the gain due to this record by comparing three decoders at the same privacy bound.

Section~\ref{sec:II} defines security and tags. Section~\ref{sec:III} explains how tags enter PA, IR, and class selection. Section~\ref{sec:IV} derives the five rates in Table~\ref{tab:1}, and Sec.~\ref{sec:V} presents the applications. Section~\ref{sec:VI} concludes. Appendix~\ref{sec:A} gives the security proofs. Appendix~\ref{sec:B} derives the reconciliation costs.
\FloatBarrier

\section{Composable security and the tagging model}\label{sec:II}

\subsection{Composable security}\label{sec:IIA}

After sifting and parameter estimation, Alice and Bob hold raw keys $K_A,K_B\in\mathbb F_2^n$. Here $n$ counts raw key bits. In direct reconciliation, Bob corrects his string to match Alice's. In reverse reconciliation, they exchange roles. We use direct reconciliation to describe the protocol.

Let $Q_0=E\,\mathrm{Pub}_0$ denote Eve's quantum system and the public record before IR, including the test results, the sifting decisions, the block length, and any disclosed tags. We write $Q_{\mathrm{fin}}$ for all of Eve's information at the end, including subsequent messages, public random seeds, and the output length. If the protocol passes, Alice and Bob output $Z_A$ and $Z_B$. An ideal protocol preserves the public record and Eve's conditional state and supplies a uniform shared key of the same length $\ell$,
\begin{equation}\label{eq:1}
  \kappa_{Z_A Z_B}^{(\ell)}=2^{-\ell}\sum_{z\in\{0,1\}^{\ell}}\ketbra{z,z}_{Z_A Z_B}.
\end{equation}
For each passing public record $j$ with output length $\ell_j$, the ideal joint state is
\begin{equation}\label{eq:1a}
  \rho^{\mathrm{ideal}}_{Z_A Z_B Q_{\mathrm{fin}}\mid j}=\kappa_{Z_A Z_B}^{(\ell_j)}\otimes\rho_{Q_{\mathrm{fin}}\mid j}.
\end{equation}
The ideal protocol preserves the probability of each public record.

We use the trace distance to quantify how well one can distinguish the real and ideal outputs. The two protocols agree on aborts, so only passing runs contribute. Let $p_{\mathrm{pass}}$ be the passing probability and let $\rho_{\mid\mathrm{pass}}$ and $\rho^{\mathrm{ideal}}_{\mid\mathrm{pass}}$ be the corresponding normalized states of $Z_A,Z_B,Q_{\mathrm{fin}}$. For every allowed attack, the composable security criterion is~\cite{benor2005universal,renner2008security}
\begin{equation}\label{eq:2}
  p_{\mathrm{pass}}\,d_{\mathrm{pass}}\le\varepsilon,\qquad d_{\mathrm{pass}}=\tfrac12\bigl\|\rho_{\mid\mathrm{pass}}-\rho^{\mathrm{ideal}}_{\mid\mathrm{pass}}\bigr\|_1.
\end{equation}
The left-hand side is zero if the protocol always aborts. The ideal key length can vary with the public record. Appendix~\ref{sec:A1} expresses the security error as a weighted sum over passing records.

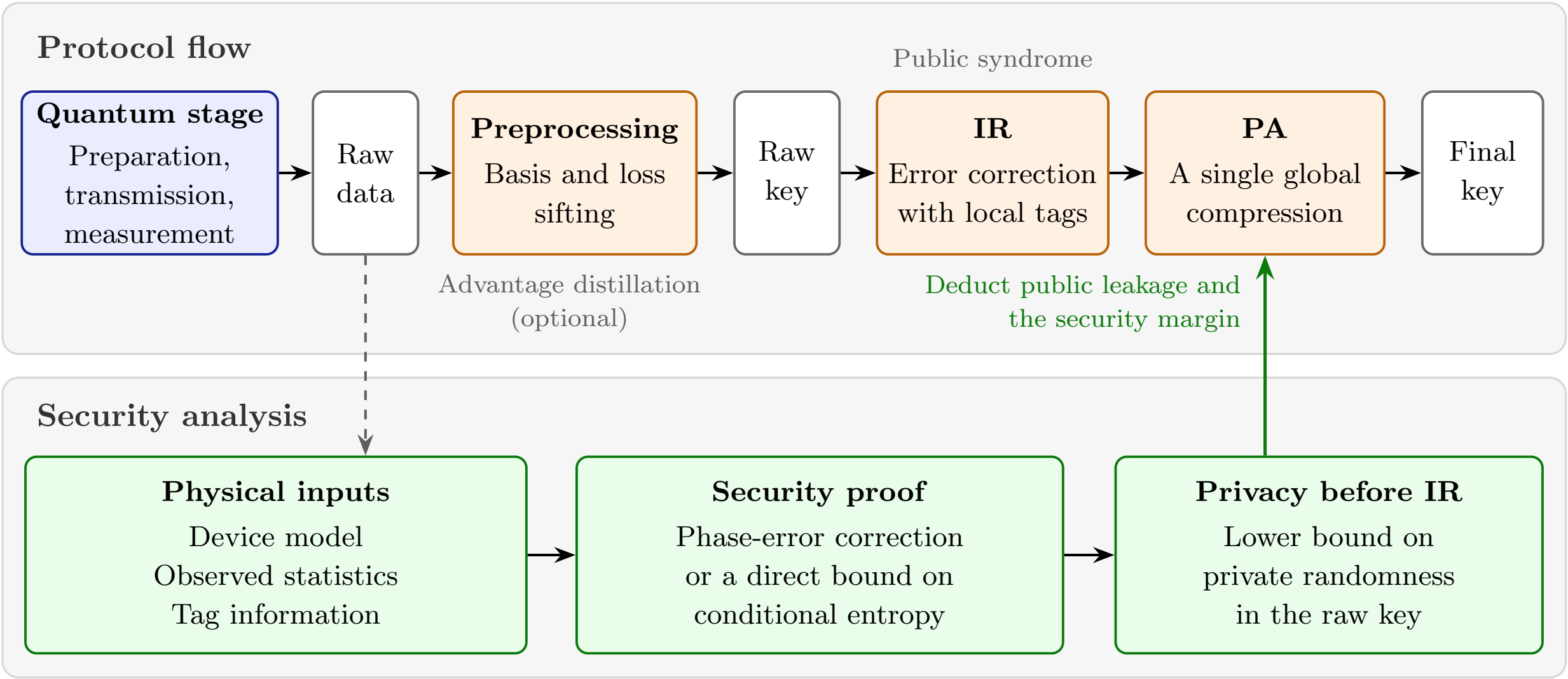
\begin{figure}[!htbp]
\centering
\definecolor{panelbg}{RGB}{246,246,246}
\definecolor{panelbd}{RGB}{216,216,216}
\definecolor{qbluebg}{RGB}{235,237,255}
\definecolor{qbluebd}{RGB}{24,35,148}
\definecolor{amberbg}{RGB}{255,241,226}
\definecolor{amberbd}{RGB}{186,98,8}
\definecolor{greenbg}{RGB}{234,253,234}
\definecolor{greenbd}{RGB}{12,122,12}
\definecolor{graybd}{RGB}{105,105,105}
\definecolor{graytxt}{RGB}{95,95,95}
\resizebox{.99\linewidth}{!}{%
\begin{tikzpicture}[
    >=Stealth, font=\footnotesize,
    box/.style={rounded corners=3.5pt, line width=.75pt, align=center,
       inner xsep=3pt, inner ysep=3pt, minimum height=1.78cm},
    qbox/.style={box,draw=qbluebd,fill=qbluebg},
    wbox/.style={box,draw=graybd,fill=white},
    obox/.style={box,draw=amberbd,fill=amberbg},
    gbox/.style={box,draw=greenbd,fill=greenbg,minimum height=2.15cm},
    panel/.style={rounded corners=5pt,fill=panelbg,draw=panelbd,line width=.65pt},
    arr/.style={->,line width=.8pt},
    title/.style={anchor=west,font=\small\bfseries,text=black!80}]
  \draw[panel] (-.25,-1.98) rectangle (16.85,1.86);
  \draw[panel] (-.25,-5.52) rectangle (16.85,-2.24);
  \node[title] at (0,1.38) {Protocol flow};
  \node[qbox,minimum width=2.80cm] (quantum) at (1.36,0) {\textbf{Quantum stage}\\[1pt]Preparation,\\transmission,\\measurement};
  \node[wbox,minimum width=1.15cm] (rawdata) at (3.72,0) {Raw\\data};
  \node[obox,minimum width=2.66cm] (preproc) at (6.01,0) {\textbf{Preprocessing}\\[2pt]Basis and loss\\sifting};
  \node[wbox,minimum width=1.15cm] (rawkey) at (8.33,0) {Raw\\key};
  \node[obox,minimum width=2.53cm] (ir) at (10.58,0) {\textbf{IR}\\[2pt]Error correction\\with local tags};
  \node[obox,minimum width=2.61cm] (pa) at (13.56,0) {\textbf{PA}\\[2pt]A single global\\compression};
  \node[wbox,minimum width=1.32cm] (finalkey) at (15.94,0) {Final\\key};
  \foreach \a/\b in {quantum/rawdata,rawdata/preproc,preproc/rawkey,rawkey/ir,ir/pa,pa/finalkey}
      \draw[arr] (\a.east) -- (\b.west);
  \node[text=graytxt,align=center,font=\scriptsize] at (5.95,-1.43) {Advantage distillation\\(optional)};
  \node[text=graytxt,font=\scriptsize] at (10.58,1.23) {Public syndrome};
  \node[title] at (0,-2.68) {Security analysis};
  \node[gbox,minimum width=5.48cm] (inputs) at (2.74,-4.18) {\textbf{Physical inputs}\\[2pt]Device model\\Observed statistics\\Tag information};
  \node[gbox,minimum width=5.32cm] (proof) at (8.69,-4.18) {\textbf{Security proof}\\[2pt]Phase-error correction\\or a direct bound on\\conditional entropy};
  \node[gbox,minimum width=4.67cm] (cert) at (14.26,-4.18) {\textbf{Privacy before IR}\\[2pt]Lower bound on\\private randomness\\in the raw key};
  \draw[arr] (inputs.east) -- (proof.west);
  \draw[arr] (proof.east) -- (cert.west);
  \draw[arr,dashed,graytxt] (rawdata.south) -- (rawdata.south |- inputs.north);
  \draw[arr,greenbd,line width=1pt] (pa.south |- cert.north) -- (pa.south);
  \node[anchor=east,text=greenbd,align=right,font=\scriptsize] at (13.42,-1.43) {Deduct public leakage and\\the security margin};
\end{tikzpicture}%
}
\caption{From raw data to a secret key. The decoder uses local tags in information reconciliation. The security proof bounds privacy before reconciliation. After accounting for the information leaked during public communication, Alice and Bob apply a single random linear hash for privacy amplification.}
\label{fig:2}
\end{figure}

Figure~\ref{fig:2} shows where the security proof enters key distillation. It bounds how much private randomness Alice's string contains before IR. Bob can use a local record in decoding without changing Alice's string or the initial privacy bound~\cite{ma2012improved}. If Alice and Bob change the string by sifting or replacing bits, they need a bound for the resulting string.

\subsection{Privacy estimation via phase-error correction}\label{sec:IIphase}

We illustrate the privacy calculation using complementarity~\cite{koashi2009simple}. In a virtual protocol, Alice holds $n$ qubits $\mathcal K$. Measuring them in the $Z$ basis must give the real raw key with its correlations to Eve and the public record. Writing $\mathcal M_Z$ for this measurement followed by discarding the auxiliary system $R_{\mathrm{aux}}$, we require
\begin{equation}\label{eq:3}
  \mathcal M_Z(\omega_{\mathcal K R_{\mathrm{aux}}Q_0})=\rho^{\mathrm{real}}_{K_A Q_0}.
\end{equation}
If Alice uses the tag record $G$ to decide which bits to discard or replace, the virtual protocol must reproduce the joint state of $K_A$, $Q_0$, and $G$ before the modification,
\begin{equation}\label{eq:4}
  \mathcal M_Z(\omega_{\mathcal K R_{\mathrm{aux}}Q_0G})=\rho^{\mathrm{real}}_{K_A Q_0G}.
\end{equation}
One can instead check Eq.~\eqref{eq:3} directly for the modified string. When only Bob uses $G$ to decode, Eq.~\eqref{eq:3} for Alice's original string suffices.

In the complementary $X$ basis the virtual decoder uses a measurement record $\Gamma$ from the auxiliary system to predict Alice's outcomes. The mismatches form the phase-error string $X^n$. Suppose it belongs, except with vanishing probability, to a list $\mathcal L$ of at most $2^t$ candidates. Distinguishing them costs at most $t$ bits to leading order. This gives a privacy contribution of $s$ bits before IR,
\begin{equation}\label{eq:5}
  \log_2|\mathcal L|\le t\quad\Longrightarrow\quad s=n-t.
\end{equation}
As shown in Appendix~\ref{sec:A2}, the parties need only a public upper bound $t$ on the logarithm of the list size. In the actual protocol, Alice and Bob implement PA by hashing their reconciled strings. A security proof can also provide $s$ directly as a lower bound on the smooth min-entropy of Alice's raw key conditioned on Eve's information. Appendix~\ref{sec:A3} shows how to use this bound to determine the key length without a virtual phase measurement.

\subsection{Definition of tags and grouping by class}\label{sec:IIB}

\begin{definition}[Tag]\label{def:1}
A tag is a classical label in a refinement of the actual or virtual process that generates the data. Erasing the label recovers the original process. A tag may be recorded by a physical device or introduced solely for the purpose of security analysis.
\end{definition}

For example, a quantum instrument consisting of completely positive, trace-nonincreasing maps $\{\mathcal N_j\}_{j\in\mathcal{G}}$ defines a refinement of a channel $\mathcal N$ if
\begin{equation}\label{eq:6}
  \begin{split}
    \mathcal N&=\sum_{j\in\mathcal{G}}\mathcal N_j,\\
    \widehat{\mathcal N}(\rho)&=\sum_{j\in\mathcal{G}}|j\rangle\!\langle j|_G\otimes\mathcal N_j(\rho),\\
    \tr_G\widehat{\mathcal N}(\rho)&=\mathcal N(\rho).
  \end{split}
\end{equation}

This refinement encompasses the systems of both legitimate parties, the virtual auxiliary registers, and Eve's information. It can describe both memoryless blocks and sequential processes with memory.

Let $\mathcal{G}=\{1,\ldots,m\}$ be a finite alphabet. Define the coordinatewise tag string, the coordinate sets for the classes, their counts, and their fractions by
\begin{equation}\label{eq:7}
  \begin{split}
    &G=(g_1,\ldots,g_n),\qquad I^j=\{i:g_i=j\},\\
    &n_j=|I^j|,\qquad q^j=\frac{n_j}{n},\qquad \sum_{j=1}^m q^j=1.
  \end{split}
\end{equation}

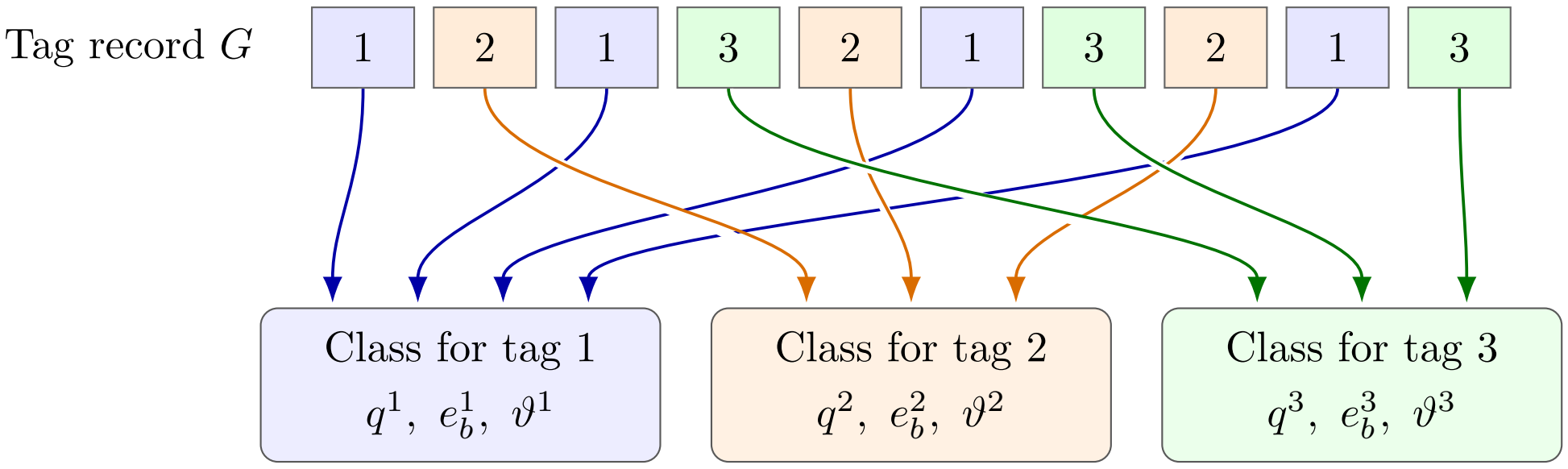
\begin{figure}[!htbp]
\centering
\begin{tikzpicture}[
    >=Latex,
    bit/.style={draw=black!60,minimum width=0.84cm,minimum height=.66cm,align=center},
    tagbox/.style={draw=black!65,rounded corners,align=center,minimum width=3.28cm,minimum height=1.26cm},
    route/.style={->,line width=.7pt,shorten >=1pt,preaction={draw=white,line width=2.3pt,-}}]
    \foreach \i/\lab/\col in {0/1/blue!10,1/2/orange!15,2/1/blue!10,3/3/green!12,4/2/orange!15,5/1/blue!10,6/3/green!12,7/2/orange!15,8/1/blue!10,9/3/green!12}
       \node[bit,fill=\col] (b\i) at (\i,0) {$\lab$};
    \node[left=.35cm of b0] {Tag record $G$};
    \node[tagbox,fill=blue!7] (class1) at (.8,-2.77)
        {Class for tag $1$\\[2pt]$q^1,\ e_b^1,\ \vartheta^1$};
    \node[tagbox,fill=orange!11] (class2) at (4.5,-2.77)
        {Class for tag $2$\\[2pt]$q^2,\ e_b^2,\ \vartheta^2$};
    \node[tagbox,fill=green!8] (class3) at (8.2,-2.77)
        {Class for tag $3$\\[2pt]$q^3,\ e_b^3,\ \vartheta^3$};
    \foreach \i/\x in {0/-1.05,2/-.35,5/.35,8/1.05}
       \draw[route,blue!65!black] (b\i.south) .. controls +(0,-.76) and +(0,.70) .. ([xshift=\x cm]class1.north);
    \foreach \i/\x in {1/-.86,4/0,7/.86}
       \draw[route,orange!85!black] (b\i.south) .. controls +(0,-.76) and +(0,.70) .. ([xshift=\x cm]class2.north);
    \foreach \i/\x in {3/-.86,6/0,9/.86}
       \draw[route,green!45!black] (b\i.south) .. controls +(0,-.76) and +(0,.70) .. ([xshift=\x cm]class3.north);
\end{tikzpicture}
\caption{Partition of the accepted positions by tag. The top row records the class of each position. The fraction $q^j$, bit-error rate $e_b^j$, and privacy contribution $\vartheta^j$ of each class enter the rates in Table~\ref{tab:1}.}
\label{fig:3}
\end{figure}

The index $j$ labels a class. Write $K_A^j$, $K_B^j$, and $X^j$ for the restrictions of the two raw strings and the virtual phase-error string to $I^j$, in their original order. As shown in Figure~\ref{fig:3}, the tag-dependent permutation $\Pi_G$ groups the bits of each raw key and of the virtual phase-error string into class-specific substrings,
\begin{equation}\label{eq:8}
  \begin{split}
    \Pi_G(K_A)&=K_A^1\circ\cdots\circ K_A^m,\\
    \Pi_G(K_B)&=K_B^1\circ\cdots\circ K_B^m,\\
    \Pi_G(X^n)&=X^1\circ\cdots\circ X^m,
  \end{split}
\end{equation}
where $\circ$ denotes concatenation. Even when neither party knows the tag positions, the permutation $\Pi_G$ can be used in the security proof while Alice and Bob hash the reconciled string in its original order.

For each class with $n_j>0$, define its bit-error rate $e_b^j$ and the overall rate $E_b$ by
\begin{equation}\label{eq:9}
  e_b^j=\frac{\operatorname{wt}(K_A^j\oplus K_B^j)}{n_j}, \qquad E_b=\sum_{j:n_j>0} q^j e_b^j.
\end{equation}

\FloatBarrier
\section{Principles of tag-based key distillation}\label{sec:III}

Two questions determine how much key Alice and Bob can distill. How much privacy can the security proof certify for the raw string? How many bits must the sender reveal to let the receiver decode it? The proof and the decoder may have access to different tags. We write $h(x)=-x\log_2 x-(1-x)\log_2(1-x)$ and $[x]_+=\max\{x,0\}$. Appendices~\ref{sec:A2} and~\ref{sec:A3} prove Theorems~\ref{thm:1} and~\ref{thm:2}, respectively, and give finite-key bounds. Appendix~\ref{sec:B} derives the reconciliation costs.

\subsection{Privacy amplification across classes}\label{sec:IIIA}

In the virtual protocol of Sec.~\ref{sec:IIphase}, suppose the phase-error rate in class $j$ is bounded by $e_p^j\le 1/2$. Then at most $2^{n_j h(e_p^j)}$ phase-error strings are possible in that class. Multiplying these bounds across classes can overestimate the number of joint patterns because correlations can rule out some combinations. For each choice of strings in the preceding classes, we therefore count only the compatible strings in the next class.

\begin{samepage}
\begin{theorem}[Privacy amplification with conditional phase-error lists]\label{thm:1}
Consider a single virtual protocol as in Sec.~\ref{sec:IIphase} in which the public record $\mathrm{Pub}_0$ and the virtual measurement outcome $\Gamma$ jointly determine the tag record $G$.

Fix an order of the $m$ classes. For each class $j$, let $\mathcal L_j(x^1,\ldots,x^{j-1})$ be the set of candidate phase-error strings compatible with the preceding strings. Suppose that
\[
  \bigl|\mathcal L_j(x^1,\ldots,x^{j-1})\bigr|\le 2^{t_j}
\]
for every choice of the preceding strings. Then the joint list $\mathcal L$ of phase-error strings satisfying all $m$ constraints has size
\begin{equation}\label{eq:10}
  |\mathcal L|\le 2^{\sum_{j=1}^m t_j}.
\end{equation}
Let $T\le n$ be a public upper bound on $\sum_j t_j$ over all tag records consistent with the public estimates. Suppose $\mathcal L$ misses the true phase-error string with vanishing probability in the sense of Appendix~\ref{sec:A2}. Alice can then extract $n-T-o(n)$ bits secure against Eve's pre-IR information by hashing her entire raw key once with an independently and uniformly chosen full-row-rank binary matrix. Neither party needs to know the tag positions.
\end{theorem}
\end{samepage}

The privacy contributions per bit of class $j$ and per raw bit of the full string are, respectively,
\begin{equation}\label{eq:11}
  \vartheta^j=1-\frac{t_j}{n_j},\qquad \Theta=\sum_j q^j\vartheta^j .
\end{equation}
Here and below, the class parameters denote their asymptotic values. The bound $t_j$ accounts for the phase-error strings in the preceding classes. Thus $\vartheta^j$ measures the additional privacy per bit contributed by class $j$ in the chosen order. When classes are correlated, adding privacy bounds derived for each class in isolation can overestimate the total privacy.

If Alice and Bob retain the entire raw key, they need only the total privacy contribution $\Theta$. A security proof can bound $\Theta$ directly using the smooth min-entropy of the raw key~\cite{renner2008security,tomamichel2011leftover}, without introducing phase errors or estimating individual class contributions. For fixed $n$ and $\Theta$, it suffices to show that
\begin{equation}\label{eq:12}
  H_{\min}^{\varepsilon_s}(K_A\mid Q)\ge n\Theta-o(n).
\end{equation}
Here $Q$ includes Eve's system, the public record before IR, and any tags granted to her. The smoothing parameter $\varepsilon_s$ vanishes as $n\to\infty$. Appendix~\ref{sec:A3} treats the case in which the bound varies with the public record.

\subsection{Information reconciliation with local tags}\label{sec:IIIB}

Suppose Bob knows the tag positions and Alice does not. Alice sends one linear syndrome of her entire string. Bob can restrict his search to error patterns consistent with the error rate of each class. This reduces the asymptotic number of syndrome bits per raw bit under ideal coding,
\begin{equation}\label{eq:13}
  h(E_b)\xrightarrow{\text{tag-assisted decoding}} c_{\mathrm{IR}}=\sum_j q^j h(e_b^j)\le h(E_b).
\end{equation}
The inequality follows from concavity of the binary entropy and is strict when the error rates of two classes of positive weight differ. If the full joint statistics of Alice's bit $A$, Bob's bit $B$, and his local tag $T_B$ are available, conditional decoding can further reduce the cost to $H(A\mid B,T_B)$~\cite{slepian1973noiseless,ma2012improved}. Appendix~\ref{sec:B} derives both decoding costs.

\begin{samepage}
\begin{theorem}[Secret-key rate after public reconciliation]\label{thm:2}
Let $\Theta$ be the privacy contribution per bit of Alice's $n$-bit input to IR, as certified by Theorem~\ref{thm:1} or Eq.~\eqref{eq:12}. If $nc_{\mathrm{IR}}+o(n)$ public syndrome bits suffice for reliable one-way reconciliation, the protocol of Appendix~\ref{sec:A3} achieves the asymptotic secret-key rate per input bit
\begin{equation}\label{eq:14}
  R=[\Theta-c_{\mathrm{IR}}]_+ .
\end{equation}
\end{theorem}
\end{samepage}

\subsection{Class selection before reconciliation}\label{sec:IIIC}

By Eqs.~\eqref{eq:11} and~\eqref{eq:13}, class $j$ contributes $q^j[\vartheta^j-h(e_b^j)]$ to $\Theta-c_{\mathrm{IR}}$ in Theorem~\ref{thm:2}. This suggests retaining only classes for which $\vartheta^j>h(e_b^j)$.

With only class statistics, Alice and Bob can estimate privacy by class~\cite{gottesman2004security} but cannot identify the bits to discard. They reconcile the full string at a cost of $h(E_b)$ per bit. If only the decoder knows the tag positions, it can use them to reduce this cost. If both parties know which positions to exclude, they can implement class selection in two ways.

\emph{Sifting.} Alice and Bob discard those positions before IR. The privacy bound for the retained string must account for any public disclosures, including its length if announced. The rate per original raw bit equals the rate in Theorem~\ref{thm:2} multiplied by the fraction retained.

\emph{Trusted filling.} When the positions are shared privately, Alice can replace each excluded bit with a fresh, uniformly random bit. Bob treats these positions as erasures. Under ideal IR, each replacement adds one bit of privacy and costs one syndrome bit, giving zero net gain. The block length stays fixed, so neither the positions nor their number need be announced.

\section{Key rates for five cases of tag access}\label{sec:IV}

We now apply the principles established in Sec.~\ref{sec:III} to derive the achievable secret-key rates for the five cases of tag access summarized in Table~\ref{tab:1}.

\subsection{Access to tags and rate conventions}\label{sec:IVA}

We assess tag visibility for each party before any public step that could reveal information about the tags. Knowing $G$ means knowing the class of each accepted bit. Even without the full record, a party may have partial information, such as the class counts $n_j$ or fractions $q^j$. We consider the following five basic cases.

\begin{enumerate}[1.]
\item\label{case:1} \emph{Public record.} Alice, Bob, and Eve know $G$.
\item\label{case:2} \emph{Privately shared record.} Alice and Bob know the same $G$ and keep it private.
\item\label{case:3} \emph{Decoder's record.} One party knows $G$ and uses it to reconstruct the other party's string.
\item\label{case:4} \emph{Aggregate statistics.} Alice and Bob have access only to the tagging model and certified aggregate statistics. Eve may know the full tag record $G$.
\item\label{case:5} \emph{Distinct local records.} Alice and Bob know different functions $T_A=f_A(G)$ and $T_B=f_B(G)$. Neither determines the full partition.
\end{enumerate}

If the parties disclose $G$, they must include it in Eve's information and evaluate the privacy bound accordingly. In Cases~\ref{case:1}, \ref{case:2}, and~\ref{case:4} we retain Alice's string. In the remaining cases we specify the reconciliation direction. We assume ideal coding and express all key rates per raw bit before class selection.

Write $\vartheta_A^j$ for the privacy contribution per bit of class $j$ before IR when Alice's string is retained, and $\vartheta_B^j$ for the reverse direction. For classes of nonzero asymptotic fraction, define
\begin{equation}\label{eq:15}
  r_A^j=\vartheta_A^j-h(e_{A|B}^j),\qquad r_B^j=\vartheta_B^j-h(e_{B|A}^j).
\end{equation}
Here $e_{A|B}^j$ denotes the mismatch rate when Bob reconstructs Alice's class-$j$ string. The contribution $r_A^j$ can be negative. Whether the parties can exclude that contribution depends on their access to the tag positions. Table~\ref{tab:1} summarizes the key distillation strategies and achievable secret-key rates for all five cases.

\subsection{Case~\ref{case:1}. Public tags}\label{sec:IVB}

Alice and Bob keep the classes $\mathcal J_+=\{j:r_A^j>0\}$ and discard the others. With the tag record public, they use the privacy bound for the retained string. For conditional phase-error lists, Appendix~\ref{sec:A2} shows how to keep discarded systems in the virtual proof when a retained class depends on them.

Alice sends a separate syndrome for each retained class. The total check matrix is block diagonal, and the syndrome lengths satisfy
\begin{equation}\label{eq:16}
  \ell_{\mathrm{IR}}^j=n_j h(e_{A|B}^j)+o(n_j).
\end{equation}

By Theorem~\ref{thm:2}, one PA step on the retained classes gives the following rate per original raw bit,
\begin{equation}\label{eq:17}
  R_1=\sum_{j=1}^m q^j\bigl[\vartheta_A^j-h(e_{A|B}^j)\bigr]_+.
\end{equation}

The positive part is taken inside the sum because Alice and Bob can agree on the positions to remove.

\subsection{Case~\ref{case:2}. Privately shared tags}\label{sec:IVC}

Trusted filling (Sec.~\ref{sec:IIIC}) allows Alice and Bob to select classes while preserving both the block length and the original positions of the retained bits.

Let $\mathcal J_-$ denote the classes to be replaced and $n_-$ the number of affected positions,
\begin{equation}\label{eq:18}
  \mathcal J_-=\mathcal{G}\setminus\mathcal J_+,\qquad n_-=\sum_{j\in\mathcal J_-}n_j.
\end{equation}

Alice replaces each bit in $\mathcal J_-$ with a fresh uniform bit $U_i$,
\begin{equation}\label{eq:19}
  \widetilde K_{A,i}=\begin{cases}
    K_{A,i},&g_i\in\mathcal J_+,\\
    U_i,&g_i\in\mathcal J_-.
  \end{cases}
\end{equation}

Bob keeps his original data. Since the replacement bits are uniformly random and independent of the retained bits, the tags, and Eve's system, each contributes one bit of privacy before IR. Applying the retained-class bound of Appendix~\ref{sec:A2} to the filled string gives, to leading order,
\begin{equation}\label{eq:20}
  s_{\mathrm{fill}}=\sum_{j\in\mathcal J_+}n_j\vartheta_A^j+n_- .
\end{equation}

Bob has no information about a replacement bit, so its mismatch rate is $1/2$. The effective parameters are
\begin{equation}\label{eq:21}
  \begin{split}
    \widetilde\vartheta_A^j&=\begin{cases}
      \vartheta_A^j,&j\in\mathcal J_+,\\
      1,&j\in\mathcal J_-,
    \end{cases}\\
    \widetilde e_{A|B}^j&=\begin{cases}
      e_{A|B}^j,&j\in\mathcal J_+,\\
      1/2,&j\in\mathcal J_-.
    \end{cases}
  \end{split}
\end{equation}

Alice sends a single syndrome of the filled string $\widetilde K_A$. Bob knows the replacement positions but has no information about the new values, so each replacement costs one syndrome bit. For the retained bits, Bob uses the bit-error rate of each class. As shown in Appendix~\ref{sec:B}, the total asymptotic reconciliation cost is
\begin{equation}\label{eq:22}
  \ell_{\mathrm{IR}}^{A\to B} =\sum_{j\in\mathcal J_+}n_j h(e_{A|B}^j)+n_-+o(n).
\end{equation}

Under ideal IR, the $n_-$ terms in Eqs.~\eqref{eq:20} and~\eqref{eq:22} cancel for each tag record. With public estimates, they cancel to leading order by uniform convergence (Appendices~\ref{sec:A3} and~\ref{sec:B}). Applying Theorem~\ref{thm:2} to the filled string gives
\begin{equation}\label{eq:23}
  R_2=\sum_{j\in\mathcal J_+}q^j[\vartheta_A^j-h(e_{A|B}^j)] =\sum_{j=1}^m q^j\bigl[\vartheta_A^j-h(e_{A|B}^j)\bigr]_+.
\end{equation}

When the effective class parameters are the same, Case~\ref{case:2} matches the leading-order key rate of public sifting (Case~\ref{case:1}) without announcing the tag positions.

\subsection{Case~\ref{case:3}. Tags known only to the decoder}\label{sec:IVD}

Suppose Alice knows $G$ and Bob does not. Bob sends a single syndrome of $K_B$, and Alice uses $(K_A,G)$ to decode. The privacy bound must now apply to Bob's key. The communication cost and the achievable rate are
\begin{equation}\label{eq:24}
  \ell_{\mathrm{IR}}^{B\to A}=n\sum_{j=1}^m q^j h(e_{B|A}^j)+o(n),
\end{equation}
\begin{equation}\label{eq:25}
  R_3=\left[\sum_{j=1}^m q^j\bigl[\vartheta_B^j-h(e_{B|A}^j)\bigr]\right]_+.
\end{equation}

If Bob holds $G$, exchange the roles of the parties. The sender lacks the selection mask, so this strategy keeps all positions and takes the positive part after summing the class contributions.

\subsection{Case~\ref{case:4}. Only class statistics are available}\label{sec:IVE}

Here the decoder uses the overall error rate $E_{A|B}=\sum_j q^j e_{A|B}^j$ and a syndrome of length $n h(E_{A|B})+o(n)$. The privacy analysis can still account for the classes separately. Theorems~\ref{thm:1} and~\ref{thm:2} give
\begin{equation}\label{eq:26}
  R_4=\left[\sum_{j=1}^m q^j\vartheta_A^j -h\!\left(\sum_{j=1}^m q^j e_{A|B}^j\right)\right]_+.
\end{equation}

For the same direction and privacy bound, the difference from Case~\ref{case:3} comes from the IR cost. Concavity gives $\sum_j q^j h(e_{A|B}^j)\le h(E_{A|B})$.

\subsection{Case~\ref{case:5}. Distinct local tags}\label{sec:IVF}

Let $T_A=(t_{A,i})$ and $T_B=(t_{B,i})$ be local records and $G$ a valid joint refinement satisfying $t_{A,i}=f_A(g_i)$ and $t_{B,i}=f_B(g_i)$. Even if neither party knows the full $G$, each can use the local record to refine the decoder's bit-error list into smaller conditional type lists.

For the direction in which Alice's key is retained, define the fractions and conditional error rates of Bob's coarse classes by
\begin{equation}\label{eq:27}
  \begin{split}
    q^{t_B}&=\sum_{j:f_B(j)=t_B}q^j,\\
    e_{A|B}^{t_B}&=\Pr[K_{A,I}\ne K_{B,I}\mid t_{B,I}=t_B],
  \end{split}
\end{equation}
where $I$ is sampled uniformly from the coordinates of a fixed data block. Define $q^{t_A}$ and $e_{B|A}^{t_A}$ analogously. The costs of one-way random linear syndromes in the two directions are
\begin{equation}\label{eq:28}
  \begin{split}
    \ell_{\mathrm{IR}}^{A\to B}&=n\sum_{t_B}q^{t_B}h(e_{A|B}^{t_B})+o(n),\\
    \ell_{\mathrm{IR}}^{B\to A}&=n\sum_{t_A}q^{t_A}h(e_{B|A}^{t_A})+o(n).
  \end{split}
\end{equation}

In either direction, the parties retain all coordinates, use a privacy bound for the retained string, and finish with a single global linear compression according to Theorem~\ref{thm:2}. Choosing the better reconciliation direction on the basis of the publicly certified parameters gives
\begin{equation}\label{eq:29}
  \begin{split}
    R_5^{A\to B}&=\left[\sum_{j=1}^m q^j\vartheta_A^j -\sum_{t_B}q^{t_B}h(e_{A|B}^{t_B})\right]_+,\\
    R_5^{B\to A}&=\left[\sum_{j=1}^m q^j\vartheta_B^j -\sum_{t_A}q^{t_A}h(e_{B|A}^{t_A})\right]_+,\\
    R_5^{\mathrm{ach}}&=\max\{R_5^{A\to B},R_5^{B\to A}\}.
  \end{split}
\end{equation}

In Case~\ref{case:5}, the local records $T_A$ and $T_B$ generally induce different partitions of the $n$ positions. A common function computable from either record alone may nevertheless define a shared coarse partition. To coordinate class selection, Alice and Bob must know in advance that their local rules select the same positions. Accidental agreement on a particular block does not suffice. In practice, protocols can combine the five strategies in Table~\ref{tab:1} at different levels. For example, given such a privately shared partition, Alice and Bob can first use trusted filling (Case~\ref{case:2}) for the excluded classes. The decoder then uses its finer local tags within the retained classes (Case~\ref{case:5}). The privacy bound must cover the filled string. Without a known nontrivial shared partition, Alice and Bob retain all $n$ positions as in Case~\ref{case:5}, with rates given by Eq.~\eqref{eq:29}.

For $A\to B$, suppose the security proof directly certifies a pre-IR privacy rate $\Theta_A$ for Alice's entire string and Bob uses conditional type decoding. In the first line of Eq.~\eqref{eq:29}, replace $\sum_j q^j\vartheta_A^j$ by $\Theta_A$ and $\sum_{t_B}q^{t_B}h(e_{A|B}^{t_B})$ by $H(A\mid B,T_B)$. We can then apply Theorem~\ref{thm:2} directly, using Bob's local tags to reduce the cost of bit-error correction.

\section{Applications}\label{sec:V}

The four examples isolate different uses of a tag. Photon number enters the phase-error analysis, whereas a double-click flag helps the receiver decode. The next two examples consider correlations between classes and different records at the two ends of a link.

\subsection{Photon-number tags and the GLLP formula}\label{sec:VA}

For a phase-randomized coherent pulse, the natural tag is the photon number $k$ emitted by Alice. In decoy-state BB84, Alice and Bob can bound the fraction of detections due to single photons without identifying their positions~\cite{lo2005decoy,ma2005practical}. We allow Eve to know the photon numbers (Case~\ref{case:4}).

For the usual GLLP bound~\cite{gottesman2004security}, three classes suffice. We distinguish vacuum ($k=0$), single-photon ($k=1$), and multiphoton ($k\ge2$, denoted by $\mathrm M$) emissions. The bound assigns zero privacy to all multiphoton events and conservatively omits the vacuum term. With $e_p^1=\min\{e_p^{1,\mathrm{U}},1/2\}$ from the single-photon phase-error estimate, the class contributions are
\begin{equation}\label{eq:30}
  \vartheta_A^0=0,\qquad \vartheta_A^1=1-h(e_p^1),\qquad \vartheta_A^{\mathrm{M}}=0.
\end{equation}

Let $Q_\mu$ and $E_\mu$ be the gain and overall bit-error rate of signal pulses of intensity $\mu$. The single-photon gain $Q_1$ is the probability that a signal pulse contains one photon and yields a detection. The fraction of single-photon events in the sifted key is $q^1=Q_1/Q_\mu$. Alice and Bob reconcile the full key at the overall error rate. Substituting Eq.~\eqref{eq:30} into Eq.~\eqref{eq:26} gives the rate per sifted bit under ideal IR,
\begin{equation}\label{eq:31}
  R_{\mathrm{GLLP}}=\bigl[q^1\bigl(1-h(e_p^1)\bigr)-h(E_\mu)\bigr]_+ .
\end{equation}

For a basis-sifting probability $p_{\mathrm{sift}}$ and a reconciliation cost of $f_{\mathrm{IR}}(E_\mu)h(E_\mu)$ bits per sifted bit, with $f_{\mathrm{IR}}\ge1$, this gives the standard decoy-state rate per emitted signal pulse~\cite{lo2005decoy,ma2005practical},
\begin{equation}\label{eq:32}
  R_\mu=p_{\mathrm{sift}}\bigl[Q_1\bigl(1-h(e_p^1)\bigr)-Q_\mu f_{\mathrm{IR}}(E_\mu)h(E_\mu)\bigr]_+ .
\end{equation}

When several classes contribute privacy, Eq.~\eqref{eq:26} recovers the multitag rate used in two-way postprocessing~\cite{ma2006decoy}. Advantage distillation can itself generate new tags. In a $B$ step, Alice and Bob each compute the parity of two raw bits. They keep the first bit if their parities agree. The tag of the surviving bit depends on both inputs. In this analysis, only two single-photon inputs give an untagged output.

\subsection{Double-click records in BB84}\label{sec:VB}

Bob's BB84 receiver has two threshold detectors. We assume basis-independent rejection of no-click events and label single and double clicks by classes~1 and~2, respectively.

In the key basis $Z$, let $P_s$ and $P_d$ be the probabilities of single and double clicks conditional on a basis match. The total gain is $Q_{\mathrm{acc}}=P_s+P_d$ and the fractions among detections are
\begin{equation}\label{eq:33}
  q^1=P_s/Q_{\mathrm{acc}},\qquad q^2=P_d/Q_{\mathrm{acc}}.
\end{equation}

First, Bob keeps both classes and assigns an independent uniform bit to each double click, so $e_{A|B}^2=1/2$. Alice retains her key and Bob decodes. Given classwise privacy bounds $\vartheta_A^1,\vartheta_A^2$, ignoring the click record in decoding gives the rate per basis-matched pulse (Case~\ref{case:4}),
\begin{equation}\label{eq:34}
  R_{\mathrm{keep\text{-}dc}}=Q_{\mathrm{acc}}\Bigl[q^1\vartheta_A^1+q^2\vartheta_A^2-h\!\left(q^1 e_{A|B}^1+q^2/2\right)\Bigr]_+.
\end{equation}

Bob can use his local double-click record during decoding (Case~\ref{case:3}). By treating double clicks as erasures, he can reduce the IR cost per raw bit to $q^1h(e_{A|B}^1)+q^2$. Theorem~\ref{thm:2} then gives
\begin{equation}\label{eq:35}
  R_{\mathrm{dc\text{-}assist}}=Q_{\mathrm{acc}}\Bigl[q^1\bigl[\vartheta_A^1-h(e_{A|B}^1)\bigr]+q^2(\vartheta_A^2-1)\Bigr]_+.
\end{equation}

At fixed privacy, the gain follows from concavity of $h$. It is strict when $0<q^2<1$, $e_{A|B}^1\ne 1/2$, and the assisted rate is positive. Bob can keep the double-click positions private.

Alternatively, Bob can discard double clicks before IR. He reports only the single-click positions to Alice, who treats the other rounds as losses.

For PA, Bob records the double-click fractions $q^2$ and $q_X^2$ in the $Z$ and $X$ bases. Assigning an independent uniform bit to each double click in the virtual protocol gives $E_X=(1-q_X^2)e_X^1+q_X^2/2$ asymptotically, where $e_X^1$ is the $X$-basis single-click error rate. With a trusted qubit source, random basis choices, and an active BB84 receiver satisfying the standard squashing model~\cite{beaudry2008squashing}, random sampling~\cite{fung2010practical} bounds the phase-error rate of \emph{all} $Z$-basis detections.

Suppose the virtual protocol also reproduces the public sifting record and its correlations with the key as in Eq.~\eqref{eq:4}. For symmetric bases and $q^2<1$, assigning all $nE_X$ possible phase errors to the $n(1-q^2)$ single clicks gives the privacy bound per retained bit~\cite{fung2011universal},
\begin{equation}\label{eq:36}
  \vartheta_{A,\mathrm{disc}}^1=1-h\!\left(\min\!\left\{\frac{1}{2},\frac{E_X}{1-q^2}\right\}\right).
\end{equation}

Bob corrects the single-click string directly using Alice's syndrome. Subtracting the ideal IR cost $h(e_{A|B}^1)$ per retained bit gives the key rate per basis-matched pulse,
\begin{equation}\label{eq:37}
  R_{\mathrm{discard\text{-}dc}}=P_s\bigl[\vartheta_{A,\mathrm{disc}}^1-h(e_{A|B}^1)\bigr]_+.
\end{equation}
The parties can deduct the actual number of public check bits without estimating the overall $Z$-basis error rate.

In Eq.~\eqref{eq:37} the IR cost depends only on the single clicks, whereas the PA cost still depends on the fraction of double clicks. A small single-click error rate alone does not establish the privacy of the retained bits.

For example, consider the standard intercept--resend model with a $k$-photon replacement pulse, ideal detection, and no loss or dark counts. Conditioned on Eve's classical measurement record $M_E$ and the public bases, the sifted bits form a Markov chain $A$--$M_E$--$B$. Selecting single clicks at Bob preserves this conditional independence. Thus $I(A;B\mid M_E,\mathrm{sift},\mathrm{single})=0$ and the secret-key rate vanishes. Yet the single-click fraction is $1/2+2^{-k}$ and the corresponding bit-error rate is $2^{-k}/(1+2^{1-k})$. For $k=10$ this is only $1/1026$. Using that number for both bit and phase errors would predict $0.978$ secret bits per single click.

In Eqs.~\eqref{eq:34} and~\eqref{eq:35}, Bob keeps all detections. For symmetric bases let $e_s$ be the single-click error rate and $E=E_X=(1-q^2)e_s+q^2/2$. Theorem~\ref{thm:2} gives the two rates per detection~\cite{ma2012improved},
\begin{equation}\label{eq:38}
  \begin{split}
    R_{\mathrm{ordinary}}/Q_{\mathrm{acc}}&=[1-2h(E)]_+,\\
    R_{\mathrm{assisted}}/Q_{\mathrm{acc}}&=[1-h(E)-(1-q^2)h(e_s)-q^2]_+.
  \end{split}
\end{equation}

In the intercept--resend example above, the overall error rate is $E=25\%$, so both rates in Eq.~\eqref{eq:38} vanish.

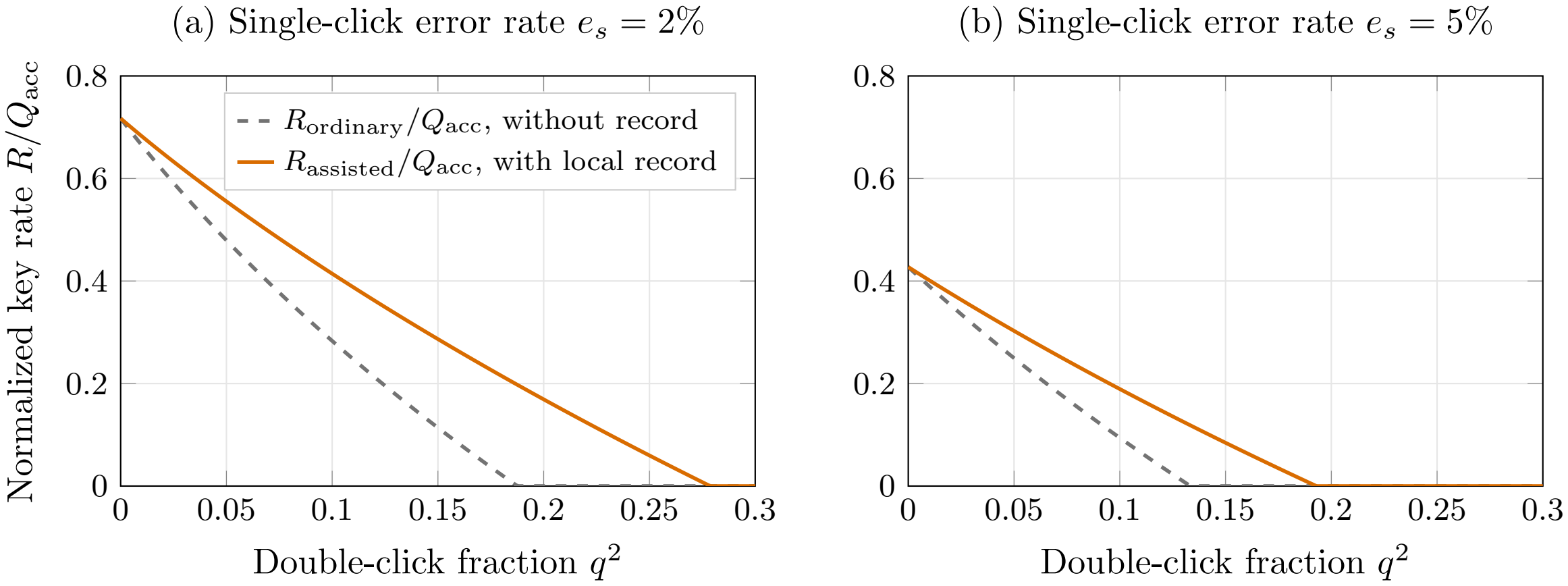
\begin{figure}[!htbp]
\centering
\begin{tikzpicture}
\begin{groupplot}[
    group style={group size=2 by 1, horizontal sep=1.5cm},
    width=7.8cm, height=5.6cm,
    xmin=0, xmax=0.30, ymin=0, ymax=0.8,
    xlabel={Double-click fraction $q^2$},
    xtick={0,0.05,0.10,0.15,0.20,0.25,0.30},
    ytick={0,0.2,0.4,0.6,0.8},
    xticklabel style={/pgf/number format/fixed,/pgf/number format/precision=2},
    grid=major, grid style={black!10},
    legend style={font=\scriptsize, draw=black!20, fill=white, at={(0.97,0.96)}, anchor=north east},
    legend cell align=left,
    legend image code/.code={\draw[#1] (0,0) -- (.36cm,0);},
    label style={font=\small}, tick label style={font=\footnotesize},
    title style={font=\small},
    every axis plot/.append style={line width=1.05pt, no markers}
]
\nextgroupplot[title={(a) Single-click error rate $e_s=2\%$}, ylabel={Normalized key rate $R/Q_{\mathrm{acc}}$}]
\addplot[black!55, dashed] table[x=d,y=ordinary]{figures/bb84_e2.dat};
\addlegendentry{$R_{\mathrm{ordinary}}/Q_{\mathrm{acc}}$, without record}
\addplot[orange!85!black] table[x=d,y=assisted]{figures/bb84_e2.dat};
\addlegendentry{$R_{\mathrm{assisted}}/Q_{\mathrm{acc}}$, with local record}
\nextgroupplot[title={(b) Single-click error rate $e_s=5\%$}]
\addplot[black!55, dashed] table[x=d,y=ordinary]{figures/bb84_e5.dat};
\addplot[orange!85!black] table[x=d,y=assisted]{figures/bb84_e5.dat};
\end{groupplot}
\end{tikzpicture}
\caption{BB84 key rates per accepted event calculated from Eq.~\eqref{eq:38}. Both strategies retain double clicks and use the same phase-error bound. Only the assisted decoder uses Bob's double-click record. The single-click error rates are (a) $2\%$ and (b) $5\%$.}
\label{fig:4}
\end{figure}

\begin{samepage}
At $e_s=2\%$ and a double-click fraction of $5\%$, using the record raises the rate from $0.4793$ to $0.5553$ bits per accepted event. At a fraction of $10\%$ the corresponding rates are $0.2832$ and $0.4143$. The largest tolerable double-click fraction increases from $18.76\%$ to $27.87\%$ at $e_s=2\%$ and from $13.34\%$ to $19.30\%$ at $e_s=5\%$ (Figure~\ref{fig:4}).
\par\end{samepage}

\subsection{Correlated phase errors in successive pairs}\label{sec:VC}

Theorem~\ref{thm:1} allows correlations between tag classes to reduce the cost of privacy amplification. We illustrate this effect using correlated phase errors in successive entangled pairs.

Channel memory can correlate phase errors in successive pairs without changing either marginal rate~\cite{macchiavello2002correlated}. Consider entanglement-based BB84 with two successive pairs per block. The public tag identifies the first or second position in each block (Case~\ref{case:1}).

After receiving the pairs, Alice and Bob select $m$ of the $m+b$ blocks uniformly at random, independently of the state. They measure both pairs in each test block in the $X$ basis and publicly compare their outcomes $A_j^X,B_j^X$ for $j=1,2$. They record the two mismatch indicators \mbox{$X_j=A_j^X\oplus B_j^X$} together. Counting the blocks with each pattern $u=(X_1,X_2)\in\{00,01,10,11\}$ gives the four observed frequencies $C_u/m$. The remaining $b$ blocks yield $n=2b$ raw bits in the~$Z$~basis.

In a virtual $X$ measurement on all pairs, Bob's outcomes predict Alice's~\cite{lo1999unconditional,shor2000simple}. This defines the phase errors on the key blocks and reproduces the test data. For any fixed virtual string, the test blocks form a sample without replacement~\cite{lo2005efficient}. Applying Eq.~(17) of Ref.~\cite{fung2010practical} to each pattern $u$ with total count $K_u$, we obtain the test-count distribution and the frequency on the key blocks,
\begin{equation}\label{eq:39}
  \Pr(C_u=k\mid K_u)=\frac{\binom{K_u}{k}\binom{m+b-K_u}{m-k}}{\binom{m+b}{m}}, \qquad P_u^{\mathrm{key}}=\frac{K_u-C_u}{b}.
\end{equation}

For $C_u=k_u$, retain all $K_u$ for which both $\Pr(C_u\le k_u\mid K_u)$ and $\Pr(C_u\ge k_u\mid K_u)$ exceed $\varepsilon_{\mathrm{PE}}/8$. The extreme values of $(K_u-k_u)/b$ give an interval for each $P_u^{\mathrm{key}}$. All distributions within these intervals form a public confidence region $\mathcal P$. Abort if it is empty. A union bound over the eight tails gives $\Pr[P^{\mathrm{key}}\notin\mathcal P]\le\varepsilon_{\mathrm{PE}}$ even for correlated blocks.

To apply Theorem~\ref{thm:1}, let $\mathcal L_1$ contain all phase-error strings $x^1$ for the first pairs that admit a string $x^2$ for the second pairs with joint empirical distribution in $\mathcal P$. For each $x^1$, the conditional list $\mathcal L_2(x^1)$ contains all such $x^2$. The lists miss the true strings with probability at most $\varepsilon_{\mathrm{PE}}$. Their respective budgets are
\begin{equation}\label{eq:40}
  t_1=b\max_{P\in\mathcal P}H_P(X_1),\qquad t_2=b\max_{P\in\mathcal P}H_P(X_2\mid X_1).
\end{equation}

To bound each nonempty $\mathcal L_2(x^1)$, draw $Y^b$ uniformly from it and choose an independent uniform block index $J$. Then $\log_2|\mathcal L_2(x^1)|\le\sum_i H(Y_i)=bH(Y_J\mid J)\le bH(Y_J\mid x^1_J)$. The law of $(x^1_J,Y_J)$ is an average of allowed empirical distributions and thus belongs to the convex set $\mathcal P$. Hence $t_2$ holds for every $x^1$. The same argument gives $t_1$ by choosing one allowed extension for each first string. Only the virtual decoder uses $x^1$. Alice and Bob use the public budget $T=t_1+t_2$ in a single PA step.

When the test and key samples grow so that $\mathcal P$ shrinks to $P$ with vanishing failure probability, the entropy chain rule gives $(t_1+t_2)/b\to H(X_1)+H(X_2\mid X_1)=H(X_1,X_2)$. Let $\delta=P_{01}+P_{10}$ be the disagreement rate. At zero bit-error rate the same test data give three asymptotic key rates per raw bit,
\begin{equation}\label{eq:41}
  \begin{split}
    R_{\mathrm{marg}}&=1-\tfrac12[H(X_1)+H(X_2)],\\
    R_{\oplus}&=1-\tfrac12[H(X_1)+\min\{H(X_2),h(\delta)\}],\\
    R_{\mathrm{joint}}&=1-\tfrac12 H(X_1,X_2)=R_{\mathrm{marg}}+\tfrac12 I(X_1;X_2).
  \end{split}
\end{equation}
The marginal estimate treats the classes separately. The simple parity bound $R_\oplus$ uses
\[
  H(X_2\mid X_1)=H(X_1\oplus X_2\mid X_1)\le h(\delta).
\]
The two marginal error rates and $\delta$ together determine the joint distribution. The bound can be loose because $h(\delta)$ ignores any dependence of the parity on $X_1$. The joint estimate reduces the PA cost relative to the marginal estimate by $I(X_1;X_2)$ bits per block. For independently repeated Bell-diagonal blocks it recovers the hashing yield~\cite{bennett1996mixed,vollbrecht2003efficient}.

Table~\ref{tab:phase} compares three models with identical marginal error rates. Independent flips give no gain. A common flip halves the PA cost.

\begin{table}[!hb]
\caption{Key rates per raw bit for two pairs with zero bit errors and $10\%$ phase errors each. Within each row, all three estimates in Eq.~\eqref{eq:41} use the same paired test records.}
\label{tab:phase}
\centering
\small
\setlength{\tabcolsep}{3pt}
\renewcommand{\arraystretch}{1.13}
\begin{tabular*}{\linewidth}{@{\extracolsep{\fill}}lcccccc@{}}
\toprule
Phase noise & $(P_{00},P_{01},P_{10},P_{11})$ & $\delta$ & $H(X_2\mid X_1)$ & $R_{\mathrm{marg}}$ & $R_{\oplus}$ & $R_{\mathrm{joint}}$ \\
\midrule
Independent flips & $(0.81,0.09,0.09,0.01)$ & $0.18$ & $0.4690$ & $0.5310$ & $0.5310$ & $0.5310$ \\
Common flip & $(0.90,0,0,0.10)$ & $0$ & $0$ & $0.5310$ & $0.7655$ & $0.7655$ \\
Common phase drift & $(0.85,0.05,0.05,0.05)$ & $0.10$ & $0.3786$ & $0.5310$ & $0.5310$ & $0.5762$ \\
\bottomrule
\end{tabular*}
\end{table}
\FloatBarrier

\begin{samepage}
For the third model, each block has state $\ket{\Phi_\phi}^{\otimes 2}$ with $\ket{\Phi_\phi}=(\ket{00}+e^{i\phi}\ket{11})/\sqrt{2}$. We draw $\phi$ independently for each block, taking $0$ with probability $0.8$ and $\pi/2$ otherwise. Given $\phi$, the two mismatches occur independently with probability $\sin^2(\phi/2)$ each. Averaging gives $P=(0.85,0.05,0.05,0.05)$. The parity bound gives no gain since $\delta=0.1$. Yet the second pair has error probability $1/2$ if the first has an error and $1/18$ otherwise. The paired counts reveal this correlation without measuring $\phi$, raising the rate from $0.5310$ to $0.5762$.
\par\end{samepage}

\subsection{Device-independent QKD with local loss records}\label{sec:VD}

In photonic DIQKD, each party has a local record of no-click events (Case~\ref{case:5}). With fixed bit assignment for losses, using the decoder's loss record lowered the threshold for symmetric links from $92.4\%$ to $90.9\%$~\cite{ma2012improved}. The record also helps with random assignment~\cite{cao2016performance}. Here we fix the assignment and privacy bound and vary only the decoder.

We include all test rounds in the Bell statistics. Let $a,b\in\{0,1,\perp\}$ denote the physical outcomes and $A=k(a)$, $B=k(b)$ the binary key bits, with $k(0)=k(\perp)=0$ and $k(1)=1$. Alice chooses $x\in\{0,1\}$ and Bob chooses $y\in\{0,1,2\}$. They use $(0,2)$ for key generation and $x,y\in\{0,1\}$ for the Clauser--Horne--Shimony--Holt (CHSH) test. The local loss flags $t_A=\mathbf{1}\{a=\perp\}$ and $t_B=\mathbf{1}\{b=\perp\}$ define four classes of $G=(t_A,t_B)$,
\begin{equation}\label{eq:42}
  1\leftrightarrow(0,0),\quad 2\leftrightarrow(1,0),\quad 3\leftrightarrow(0,1),\quad 4\leftrightarrow(1,1),
\end{equation}
with $q^j$ the probability of class $j$ at the key settings $(0,2)$.

For the binary outcomes, the CHSH score, the single-block phase-error function, and the asymptotic privacy contribution per generation round are~\cite{acin2007device,zhang2023quantum}
\begin{equation}\label{eq:43}
  \begin{split}
    S_{\mathrm{bin}}&=\sum_{x,y=0}^{1}(-1)^{xy}\sum_{a,b}(-1)^{k(a)+k(b)}P(a,b\mid x,y),\\
    e_p(S)&=\frac{1-\sqrt{S^2/4-1}}{2},\\
    F_{\mathrm{CHSH}}(S)&=1-h\bigl(e_p(S)\bigr),\qquad 2<S\le 2\sqrt2,
  \end{split}
\end{equation}
with $e_p(S)=1/2$ and $F_{\mathrm{CHSH}}(S)=0$ for $S\le2$. The function $e_p$ is convex above $2$, so a bound for a single Jordan block cannot simply be averaged at the observed CHSH score. We use the whole-block privacy bound as an input. In the complementarity approach~\cite{zhang2023quantum}, we assume a virtual process satisfying Eq.~\eqref{eq:3} under the stated device isolation, independent input choices, and test sampling, with
\begin{equation}\label{eq:44}
  \begin{split}
    &\log_2\bigl|\mathcal L(\mathrm{pub}_0,\gamma)\bigr|\le n h\bigl(e_p(S_{\mathrm{L}})\bigr)+\Delta_{\mathrm{DI}},\\
    &\Pr\!\left[\mathrm{pass}_0\wedge\bigl(X^n\notin\mathcal L(\mathrm{Pub}_0,\Gamma)\bigr)\right]\le\varepsilon_{\mathrm{DI}},
  \end{split}
\end{equation}
where $\mathrm{pass}_0$ denotes acceptance before IR and $S_{\mathrm{L}}$ is a lower confidence bound on the CHSH score. We take $S_{\mathrm{L}}\le2\sqrt2$. For $\Delta_{\mathrm{DI}}=o(n)$, $\varepsilon_{\mathrm{DI}}\to0$, and $S_{\mathrm{L}}\to S_{\mathrm{bin}}$, the privacy contribution before IR is $\Theta_A=F_{\mathrm{CHSH}}(S_{\mathrm{bin}})$. Alternatively, a smooth min-entropy bound from entropy accumulation~\cite{arnon2018practical,metger2024generalised} can enter Theorem~\ref{thm:2} directly through Eq.~\eqref{eq:12}.

Alice retains her raw key. Bob's three-outcome record is equivalent to $(B,t_B)$. Conditional decoding with this record costs
\begin{equation}\label{eq:45}
  c_{\mathrm{loc}}=H(A\mid B,t_B)=H(A\mid B)-I(A;t_B\mid B)\le\sum_t\Pr[t_B=t]h(e_{A|B}^{t})\le h(E_b).
\end{equation}

The parties fix the syndrome length before drawing the reconciliation matrix. They can use an honest operating point or estimate the conditional entropy from a random sample of rounds with the key settings, excluding those rounds from the raw key. Appendix~\ref{sec:B} gives a finite-block bound on the syndrome length for conditional type decoding. With a common CHSH privacy bound we compare three rates, corresponding to a global Hamming ball, conditional decoding with the binary record, and conditional decoding with the loss flag,
\begin{equation}\label{eq:46}
  \begin{split}
    R_0&=[F_{\mathrm{CHSH}}(S_{\mathrm{bin}})-h(E_b)]_+,\\
    R_{\mathrm{bin}}&=[F_{\mathrm{CHSH}}(S_{\mathrm{bin}})-H(A\mid B)]_+,\\
    R_{\mathrm{IR}}&=[F_{\mathrm{CHSH}}(S_{\mathrm{bin}})-c_{\mathrm{loc}}]_+.
  \end{split}
\end{equation}

To quantify this gain, consider the following physical benchmark model. With probability $\nu$, the source emits the two-qubit isotropic state
\begin{equation}\label{eq:47}
  \rho_v=v|\Phi^+\rangle\!\langle \Phi^+|+(1-v)I/4,
\end{equation}
and with probability $1-\nu$, it emits vacuum. The ideal measurements are
\begin{equation}\label{eq:48}
  \begin{split}
    &A_0=Z,\qquad A_1=X,\\
    &B_0=(Z+X)/\sqrt2,\qquad B_1=(Z-X)/\sqrt2,\qquad B_2=Z.
  \end{split}
\end{equation}

Let $P_v$ denote the binary behavior in the absence of losses and let $\eta$ be the common detection efficiency on both sides. The observed three-outcome behavior and the four class fractions are, respectively,
\begin{equation}\label{eq:49}
  \begin{split}
    P(a,b\mid x,y)&=\nu\eta^2P_v(a,b\mid x,y),\qquad a,b\in\{0,1\},\\
    P(a,\perp\mid x,y)&=\nu\eta(1-\eta)/2,\qquad a\in\{0,1\},\\
    P(\perp,b\mid x,y)&=\nu\eta(1-\eta)/2,\qquad b\in\{0,1\},\\
    P(\perp,\perp\mid x,y)&=1-\nu+\nu(1-\eta)^2,
  \end{split}
\end{equation}
\begin{equation}\label{eq:50}
  (q^1,q^2,q^3,q^4)=\bigl(\nu\eta^2,\nu\eta(1-\eta),\nu\eta(1-\eta),1-\nu+\nu(1-\eta)^2\bigr).
\end{equation}

We use this model to evaluate rates under honest operation. Correctness relies on the independent verification step and secrecy on the observed statistics through the external privacy bound. With $e=(1-v)/2$ and $u=\nu\eta$, Eq.~\eqref{eq:49} gives
\begin{equation}\label{eq:51}
  \begin{split}
    S_{\mathrm{bin}}&=2(1-\nu)+2\nu\sqrt2\,v\eta^2+2\nu(1-\eta)^2,\\
    E_b&=\nu\bigl[\eta(1-\eta)+\eta^2e\bigr],\\
    H(A\mid B)&=(1-u/2)h\!\left(\frac{E_b}{2-u}\right)+\frac{u}{2}h\!\left(\frac{E_b}{u}\right),\\
    c_{\mathrm{loc}}&=\frac{u}{2}\bigl[h(\eta e)+h(1-\eta+\eta e)\bigr]+(1-u)h\!\left(\frac{u(1-\eta)}{2(1-u)}\right),
  \end{split}
\end{equation}
where terms of zero weight are set to zero.

\begin{figure}[!b]
\centering
\definecolor{cBase}{RGB}{107,107,107}
\definecolor{cIR}{RGB}{31,119,180}
\begin{tikzpicture}
\begin{axis}[
    width=.74\linewidth, height=7.18cm,
    xmin=90, xmax=99.2, ymin=-.03, ymax=.86,
    xtick={90,91,...,99}, ytick={0,.2,.4,.6,.8},
    xlabel={Detection efficiency $\eta$ (\%)},
    ylabel={Key rate (bits per generation round)},
    grid=major, grid style={black!13,dashed},
    legend style={font=\footnotesize, draw=black!25, fill=white, rounded corners=2pt, at={(.03,.97)}, anchor=north west, inner sep=5pt, row sep=2pt},
    legend cell align=left,
    label style={font=\small}, tick label style={font=\footnotesize},
    every axis plot/.append style={line width=1.45pt,no markers}
]
\draw[black!35,densely dotted] (axis cs:95,0) -- (axis cs:95,.40);
\addplot[cIR] table[x=eta_percent,y=RIR]{figures/diqkd.dat};
\addlegendentry{$R_{\mathrm{IR}}$, decoding with loss flags}
\addplot[cBase,dashdotted] table[x=eta_percent,y=R0]{figures/diqkd.dat};
\addlegendentry{$R_0$, global Hamming ball}
\fill[cIR] (axis cs:95,.3405) circle (2.4pt);
\fill[cBase] (axis cs:95,.2508) circle (2.4pt);
\node[font=\footnotesize,cIR,fill=white,inner sep=1pt,anchor=south east] at (axis cs:94.84,.364) {$0.3405$};
\node[font=\footnotesize,cBase,fill=white,inner sep=1pt,anchor=north west] at (axis cs:95.25,.26) {$0.2508$};
\draw[->,>=Stealth,cIR,semithick] (axis cs:90.7768,.16) -- (axis cs:90.7768,.009);
\node[font=\footnotesize,cIR,fill=white,inner sep=1pt] at (axis cs:90.7768,.195) {$90.78\%$};
\draw[->,>=Stealth,cBase,semithick] (axis cs:93.37,.029) -- (axis cs:92.3137,.002);
\node[font=\footnotesize,cBase,fill=white,anchor=west,inner sep=1pt] at (axis cs:93.45,.032) {$92.31\%$};
\end{axis}
\end{tikzpicture}
\setlength{\abovecaptionskip}{0pt}
\caption{DIQKD key rates for $\nu=v=1$ from Eqs.~\eqref{eq:43}, \eqref{eq:46}, and~\eqref{eq:51}. Both curves use the same CHSH privacy bound. At this scale $R_{\mathrm{bin}}$ nearly coincides with $R_0$.}
\label{fig:5}
\end{figure}
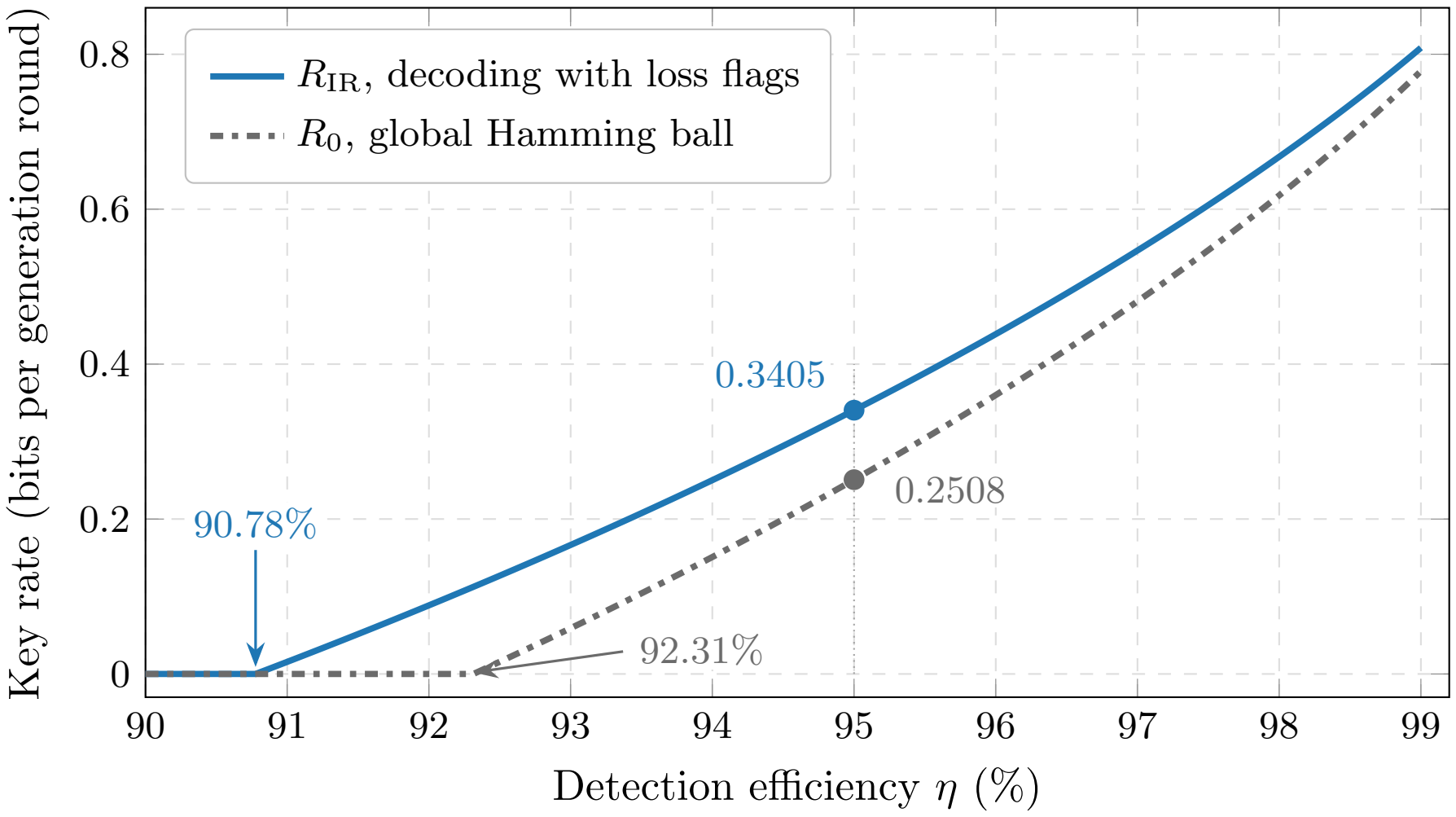

Before truncation, $R_{\mathrm{IR}}-R_{\mathrm{bin}}=I(A;t_B\mid B)$ measures the gain from the loss flag. The gain $R_{\mathrm{bin}}-R_0$ comes from the binary statistics alone.

At $\nu=v=1$, the flag lowers the threshold from $92.31\%$ to $90.78\%$ (Figure~\ref{fig:5}). The change from $90.9\%$ comes from bounding the conditional von Neumann entropy directly~\cite{woodhead2021device}.

\pagebreak[2]
At $\eta=95\%$ and $\nu=v=1$, the flag accounts for nearly all the gain (Table~\ref{tab:di}). For $\nu=0.5$, binary conditional decoding raises the rate from $0.0654$ to $0.0711$ and the flag raises it to $0.0775$.

\begin{table}[!htb]
\caption{DIQKD rates in bits per generation round for the three decoders in Eq.~\eqref{eq:46}. The gain \mbox{$\Delta R=R_{\mathrm{IR}}-R_0$} is calculated before rounding.}
\label{tab:di}
\centering
\small
\setlength{\tabcolsep}{4pt}
\renewcommand{\arraystretch}{1.065}
\begin{tabular*}{\linewidth}{@{\extracolsep{\fill}}ccccccccc@{}}
\toprule
$\nu$ & $\eta$ & $v$ & $h(E_b)$ & $c_{\mathrm{loc}}$ & $R_0$ & $R_{\mathrm{bin}}$ & $R_{\mathrm{IR}}$ & $\Delta R$ \\
\midrule
1 & 0.900 & 1 & 0.4365 & 0.3103 & 0.0000 & 0.0000 & 0.0000 & 0.0000 \\
1 & 0.908 & 1 & 0.4145 & 0.2926 & 0.0000 & 0.0000 & 0.0016 & +0.0016 \\
1 & 0.910 & 1 & 0.4088 & 0.2881 & 0.0000 & 0.0000 & 0.0156 & +0.0156 \\
1 & 0.920 & 1 & 0.3792 & 0.2646 & 0.0000 & 0.0000 & 0.0886 & +0.0886 \\
1 & 0.924 & 1 & 0.3668 & 0.2549 & 0.0073 & 0.0076 & 0.1191 & +0.1119 \\
1 & 0.930 & 1 & 0.3474 & 0.2399 & 0.0591 & 0.0593 & 0.1665 & +0.1075 \\
1 & 0.950 & 1 & 0.2757 & 0.1859 & 0.2508 & 0.2509 & 0.3405 & +0.0897 \\
1 & 0.980 & 1 & 0.1392 & 0.0893 & 0.6178 & 0.6178 & 0.6677 & +0.0499 \\
1 & 0.990 & 1 & 0.0801 & 0.0500 & 0.7782 & 0.7782 & 0.8084 & +0.0301 \\
1 & 0.950 & 0.99 & 0.2949 & 0.2160 & 0.1999 & 0.2000 & 0.2788 & +0.0788 \\
1 & 0.950 & 0.98 & 0.3135 & 0.2413 & 0.1507 & 0.1508 & 0.2229 & +0.0722 \\
0.5 & 0.950 & 1 & 0.1620 & 0.1499 & 0.0654 & 0.0711 & 0.0775 & +0.0121 \\
0.5 & 0.990 & 1 & 0.0450 & 0.0425 & 0.2868 & 0.2878 & 0.2893 & +0.0025 \\
0.5 & 0.999 & 1 & 0.0062 & 0.0059 & 0.3519 & 0.3520 & 0.3521 & +0.0002 \\
\bottomrule
\end{tabular*}
\end{table}

\FloatBarrier

\section{Conclusion and outlook}\label{sec:VI}

A tag can affect key distillation in two different ways. Shared tags allow class selection, and local tags can reduce the communication required for decoding. A security proof can use the partition to bound privacy even if neither party knows the positions. Table~\ref{tab:1} gives the rates for five patterns of access to the tags. These procedures apply whether the privacy bound for the chosen string comes from phase-error correction or a direct entropy estimate.

When Alice and Bob share the tags privately, trusted filling allows them to select classes without announcing the tag positions. Under ideal IR, it matches the leading-order key rate of public sifting for the same effective class parameters. When only one party knows the tags, choosing that party as the decoder can reduce the reconciliation cost. Even with only aggregate statistics, Alice and Bob can combine classwise privacy contributions in a single PA step, provided that a joint privacy bound accounts for correlations between classes. When Alice and Bob hold distinct local records, either party can use their own tags when decoding. They can then choose the reconciliation direction with the higher certified key rate.

Two questions arise for practical systems. First, how much can two-way processing improve the rates when the parties hold distinct local records? Local intensities, phases, and public relay announcements in measurement-device-independent~\cite{lo2012measurement}, twin-field~\cite{pittaluga2025longdistance}, and mode-pairing QKD~\cite{zhu2024field} provide natural examples. Second, for devices with memory, which correlations should the parties estimate? In Sec.~\ref{sec:VC}, the gain per raw bit is half the mutual information between the two phase errors. For longer blocks, a fixed test sample must resolve more error patterns. The resulting uncertainty in the joint frequencies can offset the gain from the correlations.

\begin{acknowledgments}\interlinepenalty=10000
We thank Chenxu Li, Zhonghao Wei, Yuting He, and Moran Zhu for helpful discussions during the early stages of this work. This work was supported by the National Natural Science Foundation of China (Grant Nos. 12575023 and 12647108) and the National Cryptography Science Foundation of China (Grant No. 2026NCSF02037).
\end{acknowledgments}

\section*{Use of Artificial Intelligence Tools}

The authors used AI tools to cross-check proofs, find relevant references, verify numerical results, develop plotting code, and assist with \LaTeX{} typesetting and language editing. The authors independently checked the proofs and numerical results and take full responsibility for the contents of this paper.

\clearpage
\appendix
\renewcommand{\thelemma}{\thesection\arabic{lemma}}
\renewcommand{\theproposition}{\thesection\arabic{proposition}}
\section{Finite-key security proofs}\label{sec:A}

\subsection{Security for variable key lengths}\label{sec:A1}

Let $\mu$ be a passing record of $\mathrm{Pub}_0$, with unconditional probability $p_\mu$. It fixes the length $n$ of Alice's input $K=K_A$ to IR. We write $Q=E_Q\,\mathrm{Pub}_0$, where $E_Q$ includes Eve's quantum system and any additional information granted to her, such as a copy of $G$. In Eqs.~\eqref{eq:3} and~\eqref{eq:4} we accordingly replace $Q_0$ by $Q$. The final reference $Q_{\mathrm{fin}}$ also includes the public messages, random seeds, decision, and output length.

Let $b$ index the final passing records, with unconditional probabilities $p_b$ and key lengths $\ell_b$. Since public records occupy orthogonal subspaces, Eqs.~\eqref{eq:1a} and~\eqref{eq:2} give
\begin{equation}\label{eq:A1}
  p_{\mathrm{pass}}d_{\mathrm{pass}}=\sum_b p_b\,D\!\left(\rho_{Z_A Z_B Q_{\mathrm{fin}}\mid b}, \kappa^{(\ell_b)}_{Z_A Z_B}\otimes\rho_{Q_{\mathrm{fin}}\mid b}\right), \qquad D(\rho,\sigma)=\tfrac12\|\rho-\sigma\|_1 .
\end{equation}
Comparing first with a state in which Bob holds a copy of Alice's key gives
\begin{equation}\label{eq:A2}
  \begin{split}
    p_{\mathrm{pass}}d_{\mathrm{pass}}&\le \Pr[\mathrm{pass}\wedge Z_A\ne Z_B]+\varepsilon_{\mathrm{sec}},\\
    \varepsilon_{\mathrm{sec}}&:=\sum_b p_b\,D\!\left(\rho_{Z_A Q_{\mathrm{fin}}\mid b}, \tau^{(\ell_b)}_{Z_A}\otimes\rho_{Q_{\mathrm{fin}}\mid b}\right),
  \end{split}
\end{equation}
where $\tau^{(\ell)}$ is the uniform $\ell$-bit state.

\emph{Privacy amplification.} We use the quantum leftover hash lemma~\cite{renner2008security,tomamichel2011leftover} in the form of Proposition~9 of Ref.~\cite{tomamichel2017largely}. For a classical string $U$ and side information $R$, write $p_{\mathrm{guess}}(U\mid R)=2^{-H_{\min}(U\mid R)}$ for the optimal guessing probability. For subnormalized states this includes their weight. If an independent public seed $F$ selects a two-universal hash to $\ell$ bits, then
\begin{equation}\label{eq:A3}
  D\!\left(\rho_{F(U)FR},\tau^{(\ell)}\otimes\rho_{FR}\right)\le \tfrac12\sqrt{2^\ell p_{\mathrm{guess}}(U\mid R)} .
\end{equation}
In particular, a uniform full-row-rank binary $\ell\times d$ matrix is two-universal for $0<\ell\le d$. Its kernel is a uniform subspace of dimension $d-\ell$, so for any fixed $w\ne0$,
\begin{equation}\label{eq:A4}
  \Pr[Fw=0]=\frac{2^{d-\ell}-1}{2^d-1}\le 2^{-\ell}.
\end{equation}
Suppose we prove secrecy for a state $\tilde\rho$ within purified distance $\eta$ of the actual input $\rho$, so that $D(\rho,\tilde\rho)\le\eta$. Replacing $\tilde\rho$ by $\rho$ can change even the ideal output, since it retains Eve's side information. By contractivity, the real and ideal outputs each change by at most $\eta$ in trace distance. The triangle inequality therefore bounds the increase in the secrecy error by $2\eta$. The same argument applies to subnormalized passing states.

\subsection{From conditional phase-error lists to privacy}\label{sec:A2}

\emph{Proof of Theorem~\ref{thm:1}.}
Fix $(\mu,\gamma)$ and hence the tag record $g$. For $g$ in the public confidence region $\mathcal C(\mu)$, write $t_j=t_j(\mu,g)$ with $0\le t_j\le n_j$. Each admissible prefix $x^{<j}=(x^1,\ldots,x^{j-1})$ has at most $2^{t_j}$ extensions in class $j$. Since $g$ fixes the positions, each complete sequence gives a unique string in the original order. Thus
\[
  |\mathcal L(\mu,\gamma)|\le\prod_{j=1}^m 2^{t_j(\mu,g)}\le 2^{T(\mu)} .
\]
This proves Eq.~\eqref{eq:10}. The virtual decoder knows $g$, so it need not take a union over feasible records. Set $\mathcal L=\varnothing$ for $g\notin\mathcal C(\mu)$.

\emph{List coverage.}
Write $\mathrm{pass}_0$ for acceptance before IR and $\varepsilon_{\mathrm{cov}}=\Pr[\mathrm{pass}_0\wedge G\notin\mathcal C(\mathrm{Pub}_0)]$. Let $E_j$ be the event that the initial tests pass, $G$ is feasible, and $\mathcal L_j(X^{<j})$ is the first list to omit the true substring. If $\Pr[E_j]\le\varepsilon_j$, the omission probability satisfies
\begin{equation}\label{eq:A5}
  \begin{split}
    \varepsilon_{\mathrm{list}}&:=\Pr[\mathrm{pass}_0\wedge X^n\notin\mathcal L]\\
    &=\varepsilon_{\mathrm{cov}}+\sum_{j=1}^m\Pr[E_j]\le\varepsilon_{\mathrm{cov}}+\sum_{j=1}^m\varepsilon_j .
  \end{split}
\end{equation}
The equality follows from disjointness. For fixed $m$, it suffices that $\varepsilon_{\mathrm{cov}}$ and each $\varepsilon_j$ vanish. A direct bound on $\varepsilon_{\mathrm{list}}$ also suffices.

\emph{Privacy before IR.} Let $\delta_\mu=\Pr[X^n\notin\mathcal L\mid\mu]$. First suppose $\delta_\mu<1$. In the virtual protocol of Sec.~\ref{sec:IIphase}, apply the predicted $Z$ corrections so that the $X$ outcomes are the phase errors. These corrections preserve the joint state of the $Z$-basis key and Eve. We take a purification of the corrected state and apply a projection controlled by $\Gamma$. For each value $\gamma$, the projector on $\mathcal K$ selects the subspace spanned by the $X$-basis vectors corresponding to the strings in $\mathcal L(\mu,\gamma)$. We then normalize the projected state. The projection succeeds with probability $1-\delta_\mu$, giving purified distance $\sqrt{\delta_\mu}$ from the original state.

For each $\gamma$ the projected $X$ distribution has support of size at most $2^{T(\mu)}$. The uncertainty relation for complementary measurements~\cite{tomamichel2011uncertainty,tomamichel2012framework} therefore gives, on the projected state,
\begin{equation}\label{eq:A6}
  H_{\min}(K\mid E_Q)_{\tilde\rho\mid\mu}\ge n-H_{\max}(X^n\mid\Gamma)_{\tilde\rho\mid\mu}\ge n-T(\mu)=:s(\mu).
\end{equation}
By Eq.~\eqref{eq:3}, $\mathcal M_Z$ maps the unprojected state to the real state of $K E_Q$. Since $\mathcal M_Z$ cannot increase purified distance, the projected state yields a $Z$-basis output within $\sqrt{\delta_\mu}$ of the real state. If $\delta_\mu=1$, the projection never succeeds. We then use the zero subnormalized state, which has guessing probability zero and purified distance $1=\sqrt{\delta_\mu}$ from the real state. In either case,
\begin{equation}\label{eq:A7}
  \sum_\mu p_\mu\sqrt{\delta_\mu}\le\sqrt{\sum_\mu p_\mu\delta_\mu}\le\sqrt{\varepsilon_{\mathrm{list}}} .
\end{equation}

Choose $0<\varepsilon_{\mathrm{pc}}<1$. If Alice hashed the entire string before IR to $\ell_0=[\lfloor s(\mu)-\log_2(1/\varepsilon_{\mathrm{pc}})\rfloor]_+$ bits with a fresh uniform full-row-rank matrix, the secrecy error would be at most $2\sqrt{\varepsilon_{\mathrm{list}}}+\tfrac12\sqrt{\varepsilon_{\mathrm{pc}}}$ by Eqs.~\eqref{eq:A3}--\eqref{eq:A7}. An empty output has zero error. Since $\varepsilon_{\mathrm{list}}\to0$, taking $\varepsilon_{\mathrm{pc}}\to0$ with $\log_2(1/\varepsilon_{\mathrm{pc}})=o(n)$ proves Theorem~\ref{thm:1}. The parties hash only once, after IR.

\emph{Sifting and trusted filling.}
Under Eq.~\eqref{eq:4}, use the same classical record $G$ for selection and for the virtual lists. Keep the discarded qubits in $R_{\mathrm{aux}}$ and add their phase-error outcomes to $\Gamma$. This supplies any discarded predecessors needed by the retained classes. Coverage of the full string then implies coverage of the retained substring.

For trusted filling, replace the excluded qubits by independent $\ket{+}$ states. Their $Z$ outcomes are fresh uniform bits and their $X$ outcomes are fixed, so they do not enlarge the list. For fixed $g$, both list exponents are bounded by $\sum_{j\in\mathcal J_+}t_j$. Filling keeps $n_-$ more positions than sifting, giving the extra $n_-$ bits in Eq.~\eqref{eq:20}. In either protocol, include any public selection information in $Q$ and use an upper bound on the retained exponent valid for every compatible $g$.

\subsection{Key length after public reconciliation}\label{sec:A3}

\emph{Proof of Theorem~\ref{thm:2}.}
Let $s\in[0,n]$ be a certified lower bound on the smooth min-entropy of the string entering IR. The phase-error argument gives $s=n-T$ by Eq.~\eqref{eq:A6}. A direct entropy bound such as Eq.~\eqref{eq:12} supplies $s$ without a virtual measurement~\cite{arnon2018practical,metger2024generalised}. The public record $\mu$ fixes $s$, the syndrome length $r$, and the verification length $v=\ell_{\mathrm{ver}}$. For $0<\varepsilon_{\mathrm{pc}}<1$, choose
\begin{equation}\label{eq:Akey}
  \ell=\left[\left\lfloor s-\log_2\frac{1}{\varepsilon_{\mathrm{pc}}}\right\rfloor-r-v\right]_+ .
\end{equation}
If $\ell=0$, the parties can output the empty string immediately. Otherwise $r+v<n$.

\emph{Reconciliation and verification.}
Given $\mu$, the parties choose a public full-row-rank binary $r\times n$ matrix $H_{\mathrm{IR}}$ independently of the input state. Alice sends $H_{\mathrm{IR}}K$. Using this syndrome and his local data, Bob either aborts or fixes a candidate $\widehat K$ with the same syndrome. Only then do the parties draw $v$ fresh rows $H_{\mathrm{ver}}$ uniformly among extensions for which $H=\binom{H_{\mathrm{IR}}}{H_{\mathrm{ver}}}$ has full row rank. Bob accepts if the announced $H_{\mathrm{ver}}K$ agrees with $H_{\mathrm{ver}}\widehat K$. Apart from these $r+v$ check bits, the parties announce only the random seeds, the decision, and the prescribed output length.

Put $d=n-r-v$. Given $H_{\mathrm{IR}}$, the kernel of $H$ is a uniform $d$-dimensional subspace of $\ker H_{\mathrm{IR}}$. For a fixed nonzero $w=\widehat K\oplus K$ in the latter space,
\begin{equation}\label{eq:Aver}
  \Pr[Hw=0]=\frac{2^d-1}{2^{n-r}-1}\le 2^{-v}.
\end{equation}
Thus the first term in Eq.~\eqref{eq:A2} is at most $2^{-v}$ for fixed $v$, or $\sum_\mu p_\mu 2^{-v(\mu)}$ if $v$ varies.

\emph{One linear hash.}
By a public rule, append $d$ rows $J_H$ to $H$ to form an invertible matrix. Given $H$ and $Y=HK$, the remaining coordinates $U=J_H K$ determine $K$ uniquely. On acceptance the parties draw a fresh uniform full-row-rank $\ell\times d$ matrix $F$ and output
\begin{equation}\label{eq:Ahash}
  Z_A=FJ_H K,\qquad Z_B=FJ_H\widehat K .
\end{equation}
Equation~\eqref{eq:A4} makes this single linear hash two-universal on each set of strings with the same public checks.

\emph{Secrecy.}
Group the initial passing records so that $n$ and $s$ are constant within each group. For each group $u$ with $p_u=\sum_{\mu\in u}p_\mu>0$, assume
\begin{equation}\label{eq:Ainput}
  H_{\min}^{\eta_u}(K\mid Q)_{\rho\mid u}\ge s .
\end{equation}
Here $\rho_{\mid u}$ is normalized and $Q$ includes $\mu$. A common bound need not hold for each $\mu$ separately. For the lists in Appendix~\ref{sec:A2}, take one group per record.

Choose a state $\tilde\rho$ within purified distance $\eta_u$ that attains the bound in Eq.~\eqref{eq:Ainput}. Extend it to Bob's actual registers without increasing the purified distance. Dephase the classical registers~\cite{tomamichel2012framework}. For each $\mu\in u$ let $g_\mu$ be the guessing probability of $K$ given $E_Q$ on the corresponding subnormalized part of this state. Since the records are classical, $\sum_{\mu\in u}g_\mu\le2^{-s}$.

For the analysis only, complete the random draws and compute $Y$ even on runs that abort early. When the decision is ignored, the matrices are independent of the input given $\mu$. Revealing $Y$ multiplies the guessing probability by at most $2^{r+v}$, since a guesser without $Y$ could guess its value uniformly. After tracing out Bob, the subnormalized passing state is bounded above by the state summed over both decisions~\cite{tsurumaru2025security}. Hence
\begin{equation}\label{eq:Aguess}
  p_{\mathrm{guess}}(U\mid E_Q H Y)_{\tilde\rho^{\mathrm{pass}}_\mu}=p_{\mathrm{guess}}(K\mid E_Q H Y)_{\tilde\rho^{\mathrm{pass}}_\mu}\le 2^{r+v}g_\mu .
\end{equation}
This step requires no compatibility between Bob's decoder and the virtual measurement of $\Gamma$.

Let $w_\mu$ be the passing weight on this part of the nearby state. Applying Eq.~\eqref{eq:A3} to each normalized passing part of positive weight and multiplying by $w_\mu$ gives, by Cauchy--Schwarz,
\begin{equation}\label{eq:Anear}
  \begin{split}
    \widetilde\varepsilon_{{\mathrm{sec}},u}&\le\tfrac12\sum_{\mu\in u:\,\ell>0} \sqrt{w_\mu\,2^{\ell+r+v}g_\mu}\\
    &\le\tfrac12\sqrt{\varepsilon_{\mathrm{pc}}\,2^s \left(\sum_{\mu\in u}w_\mu\right)\left(\sum_{\mu\in u}g_\mu\right)}\le\tfrac12\sqrt{\varepsilon_{\mathrm{pc}}} .
  \end{split}
\end{equation}
Here $\ell$, $r$, and $v$ may vary with $\mu$. Returning to the real state and averaging over $u$ yields
\begin{equation}\label{eq:Asec}
  \varepsilon_{\mathrm{sec}}\le 2\sum_u p_u\eta_u+\tfrac12\sqrt{\varepsilon_{\mathrm{pc}}} .
\end{equation}
For phase-error lists, Eq.~\eqref{eq:A7} bounds the first term by $2\sqrt{\varepsilon_{\mathrm{list}}}$. If a common entropy bound is given directly on the subnormalized initial passing state, the same proof uses its original weights throughout and adds twice its smoothing parameter.

\emph{Asymptotic rate.}
Take $v\to\infty$, $\varepsilon_{\mathrm{pc}}\to0$ and $\sum_u p_u\eta_u\to0$, with $v,\log_2(1/\varepsilon_{\mathrm{pc}})=o(n)$. Under honest operation, assume that the initial tests pass with probability tending to one and that the decoding failure probability tends to zero. Appendix~\ref{sec:B} gives sufficient syndrome lengths for reliable decoding. With $s\ge n\Theta-o(n)$ and $r=nc_{\mathrm{IR}}+o(n)$, Eq.~\eqref{eq:Akey} then gives the rate in Eq.~\eqref{eq:14}. The rates in Table~\ref{tab:1} use the original raw length as denominator. When the parameters are estimated, the bounds used for these rates must converge uniformly over the feasible records on typical honest runs.

\emph{Additional public messages.}
Suppose the parties announce a further value $C$ with at most $M$ possibilities before drawing the matrices, keeping the same input string. If $C$ was not included in $Q$, the guessing probabilities on the refined records sum to at most $M2^{-s}$. Subtracting $\lceil\log_2 M\rceil$ inside the positive part in Eq.~\eqref{eq:Akey} cancels this factor in Eq.~\eqref{eq:Anear}, even if $r$ depends on $C$.

\emph{Encrypted checks.}
If the parties mask the $r+v$ check bits with independent uniform preshared bits, the ciphertexts are independent of the input and Eve's information before conditioning on acceptance. The same argument applies with no check leakage and a hash on all $n$ bits. On a positive-length passing branch the gross length is $\lfloor s-\log_2(1/\varepsilon_{\mathrm{pc}})\rfloor$. Deducting the pad gives Eq.~\eqref{eq:Akey}. Pad bits already used are consumed even on abort.

\section{Information reconciliation with random linear syndromes}\label{sec:B}

Fix a public record $\mu$ before IR. Let $K\in\mathbb F_2^n$ be Alice's string after any sifting or filling, and let $Y^n$ denote Bob's data. Bob forms a list $\mathcal D(Y^n)$ before the parties draw the check matrix. For a public $L\ge0$, define the event $\Omega=\{K\in\mathcal D(Y^n),\,|\mathcal D(Y^n)|\le 2^L\}$.

\begin{proposition}[Random syndrome decoding]\label{prop:B1}
The parties draw $H_{\mathrm{IR}}$ uniformly from the full-row-rank binary $r\times n$ matrices, independently of the state given the public record. Alice sends $H_{\mathrm{IR}}K$. Bob proceeds to verification if exactly one candidate matches the syndrome and aborts otherwise. Let $P_{\mathrm{fail}}$ be the probability of a decoding abort or an incorrect candidate. For any $\beta>0$,
\begin{equation}\label{eq:Bsyndrome}
  r=\min\{n,\lceil L+\beta\rceil\}\quad\Longrightarrow\quad P_{\mathrm{fail}}\le\Pr[\Omega^c]+2^{-\beta}.
\end{equation}
\end{proposition}

\begin{proof}
Fix the strings and the list on $\Omega$. If $r=n$, the syndrome determines $K$ uniquely. If $r<n$, each other candidate matches the syndrome with probability at most $2^{-r}$ by Eq.~\eqref{eq:A4}. A union bound over at most $2^L-1$ candidates gives a collision probability at most $2^{L-r}\le2^{-\beta}$. Adding the probability of $\Omega^c$ proves Eq.~\eqref{eq:Bsyndrome}.
\end{proof}

Averaging over public records gives the same bound for all blocks entering IR. This controls decoding failure under honest operation. The independent verification in Appendix~\ref{sec:A3} bounds the probability of accepting unequal keys. If Eq.~\eqref{eq:Akey} gives no positive key length, the parties can output the empty string without sending a syndrome.

\emph{Decoding by error class.} Write $Y_i=(K_{B,i},t_i)$, where $t_i$ is the class known to Bob at position $i$. The label may be coarse or constant. Let $I_t=\{i:t_i=t\}$ and $n_t=|I_t|$. Public estimates specify a nonempty set $\mathcal N_{\mathrm{IR}}$ of possible count vectors summing to $n$ and a closed interval $J_t\subseteq[0,1]$ for each class error rate. Bob includes a string $k$ if, for every nonempty class,
\begin{equation}\label{eq:Binterval}
  \frac{\operatorname{wt}((k\oplus K_B)_{I_t})}{n_t}\in J_t .
\end{equation}
With only an upper bound $u_t$, the interval $J_t=[0,u_t]$ defines a Hamming ball. For a filled class Bob takes $J_t=[0,1]$, allowing all $2^{n_t}$ error patterns.

Let $\lambda_t=\max_{p\in J_t}h(p)$. Each nonempty class admits at most $2^{n_t\lambda_t}$ patterns. If there are any such patterns, let $U$ be uniform over them. By subadditivity and concavity,
\[
  \log_2|\operatorname{supp}(U)|=H(U)\le\sum_{i=1}^{n_t}H(U_i)\le n_t h\!\left(\frac{\mathbb E[\operatorname{wt}(U)]}{n_t}\right)\le n_t\lambda_t,
\]
since the mean error fraction lies in $J_t$. Multiplying the class bounds gives the public choice
\begin{equation}\label{eq:Bcount}
  L=\max_{(m_t)_t\in\mathcal N_{\mathrm{IR}}}\sum_t m_t\lambda_t .
\end{equation}
If the counts and the true error fractions of all nonempty classes satisfy the public bounds except with probability $\varepsilon_{\mathrm{typ}}$, Eq.~\eqref{eq:Bsyndrome} gives $P_{\mathrm{fail}}\le\varepsilon_{\mathrm{typ}}+2^{-\beta}$. This argument allows correlated errors.

For a fixed number of classes, take $\varepsilon_{\mathrm{typ}}\to0$, $\beta\to\infty$ and $\beta=o(n)$. Suppose $m_t/n\to q^t$ uniformly over $\mathcal N_{\mathrm{IR}}$ and $\lambda_t\to h(e_b^t)$ for classes of positive limiting weight. Then
\begin{equation}\label{eq:Brate}
  \frac{r}{n}\longrightarrow\sum_t q^t h(e_b^t)\le h\!\left(\sum_t q^t e_b^t\right).
\end{equation}
The last inequality follows from concavity. Here a filled class has $e_b^t=1/2$ and costs one bit per position.

With public tags (Case~\ref{case:1}), apply Proposition~\ref{prop:B1} separately to each retained class and sum the failure bounds. The resulting block-diagonal matrix has full row rank. Each retained class of positive limiting weight satisfies Eq.~\eqref{eq:16}. A single syndrome suffices for the other cases. Trusted filling gives Eq.~\eqref{eq:22} in Case~\ref{case:2}. Using the decoder's full tags in Case~\ref{case:3}, a constant label in Case~\ref{case:4}, or local tags in Case~\ref{case:5} gives the costs in Eqs.~\eqref{eq:24}, \eqref{eq:26}, and~\eqref{eq:28}, respectively. For reverse reconciliation, exchange Alice and Bob.

\emph{Conditional type decoding.} Bob can also exploit the full joint statistics of Alice's bit $A$ and his observation $Y$~\cite{slepian1973noiseless}. For a public threshold $c\in[0,1]$, define
\begin{equation}\label{eq:Btypes}
  \mathcal D_c(y^n)=\{k\in\mathbb F_2^n:\widehat H(k\mid y^n)\le c\}.
\end{equation}
Here $\widehat H$ is the empirical conditional entropy. For each of the $d$ possible values $y$, let $n_y$ count its occurrences and $w_y$ count the ones of $k$ at those positions. There are at most $(n+1)^d$ choices of $(w_y)_y$. Each admissible choice contributes at most
\[
  \prod_{y:n_y>0}\binom{n_y}{w_y}\le 2^{\sum_{y:n_y>0} n_y h(w_y/n_y)}\le 2^{nc}
\]
strings. Proposition~\ref{prop:B1} therefore gives
\begin{equation}\label{eq:Bconditional}
  L=nc+d\log_2(n+1),\qquad P_{\mathrm{fail}}\le\Pr[\widehat H(K\mid Y^n)>c]+2^{-\beta}.
\end{equation}

For fixed $d$, choose $c=c_n\to H(A\mid Y)$ so that the tail probability in Eq.~\eqref{eq:Bconditional} vanishes. With $\beta\to\infty$ and $\beta=o(n)$, this gives $r/n\to H(A\mid Y)$. In Sec.~\ref{sec:VD}, $Y=B$ has two possible values and $Y=(B,t_B)$ has three. These choices give the two conditional decoding costs in Eq.~\eqref{eq:46}. Writing $W=A\oplus B$ also gives the first inequality in Eq.~\eqref{eq:45}, since
\[
  H(A\mid B,t_B)=H(W\mid B,t_B)\le H(W\mid t_B)=\sum_t\Pr[t_B=t]h(e_{A|B}^t).
\]

If the parties additionally announce an adaptive length $r$ before drawing $H_{\mathrm{IR}}$, Appendix~\ref{sec:A3} accounts for this message at a cost of at most $\lceil\log_2(n+1)\rceil$ bits.

\clearpage
\bibliography{GLLP19}

\end{document}